\documentclass{jkas}

\usepackage{amsmath}
\usepackage{amssymb}

\def\year{2026}

\def\volume{00}
\def\issue{0}
\def\beginpage{1}
\date{}

\definecolor{green}{RGB}{0,153,0}

\title{Dual AGNs from Supermassive Black Hole Pairs in Horizon Run 5}

\author[1,$\star$]{Juhan Kim}{0000-0002-4391-2275}
\author[2,3]{Jihye Shin}{0000-0001-5135-1693}
\author[2]{Jaehyun Lee}{0000-0002-6810-1778}
\author[4]{Yonghwi Kim}{0000-0003-4164-5414}

\affil[1]{Center for Advanced Computation, Korea Institute for Advanced Study,
85 Hoegiro, Dongdaemun-gu, Seoul 02455, Republic of Korea}
\affil[2]{Korea Astronomy and Space Science Institute, 776 Daedeok-daero,
Yuseong-gu, Daejeon 34055, Republic of Korea}
\affil[3]{Department of Astronomy and Space Science, University of Science and Technology, Daejeon 34113, Republic of Korea}
\affil[4]{Korea Institute of Science and Technology Information,
245 Daehak-ro, Yuseong-gu, Daejeon 34141, Republic of Korea}

\def\corrauthor{J. Kim, \email{kjhan@kias.re.kr}}
\def\runningauthor{Kim et al.}
\def\runningtitle{Dual AGNs from SMBH Pairs in HR5}

\def\keywords{black hole physics, galaxies: active, galaxies: evolution,
methods: numerical, large-scale structure of the universe}

\def\abstracttext{%
We present the demographics of supermassive black hole (SMBH) pairs and dual
active galactic nuclei (AGNs) in Horizon Run 5 (HR5), a cosmological
hydrodynamic simulation which combines a gigaparsec-scale volume with
kiloparsec resolution. During the run, HR5 removes 789,115 SMBH sink
particles from close pairs. The recovered histories of the sink particles
resolve 73 percent of the removals between consecutive outputs. For each
resolved removal we assign a primary, the surviving SMBH most likely to have
swallowed the removed SMBH, and call the resulting event a possible binary
capture. The histories identify neither the actual partner nor any subsequent
physical coalescence. Most removed SMBHs remain near the seed mass. These
low-mass removals dominate the measured rate of possible binary captures.
Across the 17 outputs with AGN catalogues, we select 12,620 active pairs
with three-dimensional separations from $0.5$ to $30\,\mathrm{pkpc}$ inside
the uncontaminated high-resolution region. Among them, 11,617 reside in two
distinct galaxies. At $z=2.848$ the distinct-host pairs have a number density of
$(1.45\pm0.12)\times10^{-4}\,\mathrm{cMpc^{-3}}$. A
Madau-Dickinson double power law fitted to the measured densities peaks at
$z=2.97^{+0.23}_{-0.88}$. Using the control sample of single-AGN
system, we find that the fraction of dual-AGN 
systems whose two host galaxies merge within $0.5\,\mathrm{Gyr}$ agrees with
the single-AGN fraction at $z=3.394$ and $z=1.499$. When the matching uses
only the SMBH properties, dual AGN candidates undergo later binary captures
more frequently than single-AGN pairs. The excess is not robust: it survives
the FABLE mass selection and the matching of host properties separately but
disappears when both are applied. The assigned primary is
not a directly identified partner. We therefore treat the excess as a
descriptive difference rather than as evidence for orbital decay accelerated
by simultaneous activity.
}

\begin{document}
\jkashead

\section{Introduction}\label{sec:introduction}

Following the merger of two galaxies, the supermassive black holes (SMBHs) 
originating from the separate progenitor systems often sink toward the 
center of the remnant and become gravitationally bound as a binary 
\citep{Begelman1980,Milosavljevic2001}. Initially, dynamical friction 
exerted by the background dark matter, stars, and gas efficiently shrinks 
the binary orbit \citep{Chandrasekhar1943,Ostriker1999,Mayer2007}. As 
the binary hardens, it continues to decay by transferring orbital energy 
and angular momentum to the surrounding nuclear stars and gas 
\citep{Quinlan1996,Yu2002,Escala2005,Dotti2007}. Ultimately, gravitational 
wave emission dictates the final inspiral, but only at substantially 
smaller, sub-parsec separations \citep{PetersMathews1963,Peters1964}. 
Consequently, the evolutionary trajectory from a macro-scale galaxy 
merger to a true SMBH coalescence traverses multiple distinct physical 
regimes \citep{Merritt2005,Colpi2014}.

State-of-the-art cosmological hydrodynamic simulations routinely track 
galaxy assembly and SMBH growth across representative cosmic volumes 
\citep[e.g.,][]{Vogelsberger2014,Dubois2014,Schaye2015,Pillepich2018,Dave2019,Ni2022}, 
typically utilizing sink particles to represent the SMBHs 
\citep{Springel2005,Booth2009,Dubois2012,Tremmel2017,Lee2021}. However, 
the inherent spatial resolution of these large-scale runs remains orders 
of magnitude larger than the scales where gravitational radiation 
dominates the binary orbit. Because resolving this final inspiral is 
computationally unfeasible in a cosmological context, simulations resort 
to numerical prescriptions that simply delete one sink particle from a 
close pair once their separation and relative velocity fall below 
prescribed threshold limits \citep[e.g.,][]{Springel2005,Dubois2012}. 
We designate this algorithmic event as a \textit{binary capture}, strictly 
reserving the term \textit{coalescence} for the genuine physical union of 
the two SMBHs following their unresolved parsec and sub-parsec evolution. 
Furthermore, when the primary partner in such an algorithmic event must 
be heuristically assigned during post-processing rather than being 
dynamically recorded at runtime, we classify the event as a 
\textit{possible binary capture}.

The high-resolution region of the Horizon Run 5 (HR5) simulation spans 
over a gigaparsec along its longest axis while maintaining a 
kiloparsec-scale spatial resolution \citep{Lee2021}. This expansive 
volume naturally harbors a statistically robust population of massive 
galaxies hosting central SMBHs, enabling a comprehensive measurement of 
how binary capture rates evolve with redshift and SMBH mass. Crucially, 
however, the discrete HR5 histories do not explicitly identify the capture 
partner during these events. The individual masses and the relative orbit 
of the pair exactly at the moment of capture provide the fundamental 
initial conditions for modeling the subsequent sub-grid orbital decay. 
Had the simulation actively logged the exact partner of each removed 
SMBH, it would have deterministically provided these vital quantities 
for every capture event in HR5.

Observationally, dual AGNs serve as a crucial electromagnetic probe of 
SMBH pairs within interacting galaxies \citep{Komossa2003,Koss2012,DeRosa2019}. 
Before descending into the unresolved nuclear regime, two simultaneously 
accreting SMBHs separated by kiloparsec scales are classified as dual-AGN 
candidates. Because this simultaneous accretion is intrinsically episodic, 
the observed fraction of AGNs with an active companion is highly sensitive 
to the chosen luminosity threshold, obscuration effects, projected 
separations, and the duty cycles of simultaneous accretion 
\citep{Liu2011,VanWassenhove2012,Capelo2017}. Recently, high-resolution 
Hubble and JWST imaging from the COSMOS-Web survey identified 
approximately 28 bona fide dual-AGN systems with projected separations 
below $15\,\mathrm{kpc}$ out of a parent sample of 571 moderate-luminosity, 
X-ray-selected AGNs \citep{Li2025}. Because this parent sample is drawn 
from a uniform X-ray selection across a single contiguous field---and 
subjected to an identical companion search---the resulting dual-AGN fraction 
represents a rigorous population-level statistic rather than a mere 
compilation of serendipitous individual detections. Nevertheless, while 
this fraction effectively constrains simultaneous accretion and 
kiloparsec-scale residence times, it cannot independently predict the 
ultimate probability of a physical SMBH coalescence.

In the theoretical domain, cosmological simulations can identify dual 
AGNs at a specific output and track their subsequent evolutionary 
trajectories, yet the predicted outcomes diverge significantly across 
different simulation suites. For instance, the Romulus25 simulation 
reveals a highly heterogeneous population, encompassing rapidly decaying 
pairs, slowly evolving pairs, and binaries that never coalesce 
\citep{Saeedzadeh2024}. Conversely, the ASTRID simulation estimates that 
30 to 70 percent of observationally selected dual AGNs will coalesce 
within approximately $1\,\mathrm{Gyr}$, though this fraction remains 
heavily dependent on survey selection criteria \citep{Chen2025DualGW}. 
Furthermore, other studies indicate that an algorithmic binary capture 
may actually precede the final morphological completion of the 
host-galaxy merger by several gigayears \citep{Buttigieg2025}. 
Consequently, a numerical binary capture must be interpreted as an 
intermediate milestone in the protracted process of orbital decay, 
rather than its final stage.

These stark theoretical discrepancies stem directly from the underlying 
sub-grid prescriptions. Each simulation suite deploys its own proprietary 
recipes for SMBH seeding, gas accretion, AGN feedback, and the unresolved 
dynamical friction responsible for drawing pairs together. Moreover, 
each code executes the numerical removal of sink particles at its own 
unique resolution scale. As a result, even under a standardized luminosity 
threshold, the predicted cosmic abundance of dual AGNs can fluctuate by 
up to two orders of magnitude across different simulations 
\citep{PuertoSanchez2025}. The finite simulated volumes impose severe 
limitations as well. For example, the periodic $L=25\,\mathrm{cMpc}$ box 
of Romulus25 inherently lacks extremely massive hosts and overdense 
environments; a volume of this scale simply cannot capture the full 
environmental diversity required to accurately constrain the abundance 
of a rare population. In stark contrast, the HR5 high-resolution region 
encompasses a volume nearly three orders of magnitude larger at the same 
kiloparsec resolution, allowing it to probe the extreme environments 
and massive halos that smaller boxes inevitably miss.

To systematically address these issues, this paper leverages the HR5 
histories to identify possible binary captures from the numerical removal 
of sink particles, subjects the heuristically assigned primaries to 
phase-space diagnostics, and measures the abundance of dual AGNs residing 
in distinct host galaxies. By employing rigorous matching techniques, we 
compare dual-AGN systems directly against single-AGN controls, tracking 
the coupled post-selection evolution of both the SMBHs and their host 
galaxies. The paper is organized as follows. Section~\ref{sec:hr5} 
outlines the HR5 simulation, its black hole prescription, the 
SMBH-to-galaxy association logic, and the mass definitions used in our 
population analysis. Section~\ref{sec:catalogue} details our heuristic 
algorithm for assigning a primary to each removed sink particle and tests 
these candidate pairs in phase space. Section~\ref{sec:rates} quantifies 
the redshift evolution of the capture rates and dissects the mass 
distributions of the candidate pairs. Section~\ref{sec:dual_agn} examines 
the cosmic abundance of dual AGNs, tracks their host-galaxy mergers, and 
contrasts their subsequent capture rates with those of single-AGN systems. 
Section~\ref{sec:discussion} provides a physical interpretation of our 
findings and outlines the precise measurements required for future 
sub-grid coalescence modeling. Finally, Section~\ref{sec:summary} 
summarizes our core conclusions, reiterating the fundamental caveat that 
neither a heuristically assigned primary nor a possible binary capture 
can inherently establish true physical coalescence.

\section{Horizon Run 5}\label{sec:hr5}

\subsection{Simulation Volume and Cosmology}

Horizon Run 5 uses a periodic box with a side length of
$1049\,\mathrm{cMpc}$. The high-resolution region spans
$1049\times119\times127\,\mathrm{cMpc}^{3}$.

Low-resolution particles that surround the high-resolution region migrate inward
as structure grows. The zoom-boundary mask of \citet{Lee2021} marks the cells
which these particles have invaded. The present analysis keeps only the cells
outside the mask. A uniform grid of $1049\times160\times160$ cells of about
$1\,\mathrm{cMpc}$ covers the zoom region. The construction smooths the
particles at refinement level 12 and below with a Gaussian kernel of the same
width and assigns the resulting contamination density to each cell. A cell is
retained where that density falls below $10^{-5}$, which places every retained cell more than
about $3\,\mathrm{cMpc}$ from the nearest low-resolution particle.

The contamination grows with time. The mask is therefore rebuilt at every
output. The retained comoving volume decreases from
$1.36\times10^{7}\,\mathrm{cMpc}^{3}$ at $z\simeq15$ to
$1.28\times10^{7}\,\mathrm{cMpc}^{3}$ at $z=0.625$. Every volume-normalized
measurement uses the retained volume of the same output. For each sink particle we record whether the mask retains the position. The redshift-dependent
measurements then use only the retained sink particles. The evolution histories
keep every sink particle regardless of the flag.

The
cosmological parameters are $\Omega_{\rm m}=0.3$, $\Omega_{\Lambda}=0.7$,
$\Omega_{\rm b}=0.047$, and
$H_0=68.4\,\mathrm{km\,s^{-1}\,Mpc^{-1}}$ \citep{Lee2021}. The adopted
parameters agree with the Planck measurements \citep{Planck2016}.

RAMSES solves the hydrodynamic equations with adaptive mesh refinement \citep{Teyssier2002}.
In HR5 the maximum grid level increases by one at the predefined epochs
$a=0.0125$, 0.025, 0.05, 0.1, 0.2, 0.4, and 0.8, which maintains an approximately
constant physical resolution of $1\,\mathrm{kpc}$. The final output at $z=0.625$
has a finest comoving cell size of approximately $2\,\mathrm{ckpc}$. Gas cells
refine or derefine according to their matter density within the maximum grid
level. The refinement level therefore changes with redshift and with local
environment, which leaves the numerical capture radius dependent on both
quantities.

Throughout this paper an output is one state of the run saved to disk, and a
catalogue is a data product derived from an output. HR5 saved 297 outputs.
The sink-particle histories used in Section~\ref{sec:catalogue} record the
mass, position, and velocity of every SMBH at each of the 278 consecutive
outputs from output 19 at $z=15.55$, the first that contains a sink particle,
to the final output 296 at $z=0.625$. Consecutive outputs are separated by
0.009 to $0.115\,\mathrm{Gyr}$ of cosmic time, with a median of
$0.020\,\mathrm{Gyr}$ and a median redshift interval of 0.005. The median
spacing is about $0.02\,\mathrm{Gyr}$ above $z=5$ and below $z=1.5$, and
widens to 0.036 and $0.068\,\mathrm{Gyr}$ between $z=5$ and 3 and between
$z=3$ and 1.5. Galaxy catalogues, which comprise the FoF halos, the PSB
galaxies, and their descendant links, exist at 129 outputs. They follow every
output between $z=5$ and 1.5 but only one output in six below $z=1.5$, where
they are spaced by about $0.12\,\mathrm{Gyr}$. AGN catalogues, which assign a
bolometric luminosity to every SMBH, exist at 17 outputs: seven between
$z=13.61$ and 9.27 and ten at $z=8.666$, 7.166, 5.989, 4.946, 4.074, 3.394,
2.859, 2.848, 1.499, and 0.625. Each of these 17 outputs also has a galaxy
catalogue.

\subsection{Black Hole Formation and Growth}
HR5 models the formation and growth of SMBHs with the prescriptions of
\citet{Dubois2021} and represents each SMBH as a sink particle. A new sink particle of
$M_{\rm BH}=10^{4}\,M_{\odot}$ forms where the gas density exceeds
$n_{\rm H,0}=0.1\,\mathrm{H\,cm^{-3}}$ and no existing black hole lies within
$50\,\mathrm{ckpc}$. Each sink particle accretes gas at a Bondi-Hoyle-Lyttleton
rate boosted by $\alpha=(\rho/\rho_0)^{2}$ above the star formation threshold
$\rho_0$ and capped at the Eddington rate. HR5 also applies a subgrid drag force
from the unresolved gas around each sink particle
\citep{Dubois2012,Dubois2013}. The Eddington ratio
$\chi=\dot{M}_{\rm BH}/\dot{M}_{\rm Edd}$ selects one of two feedback modes. A
sink particle with $\chi\leq0.01$ drives a bipolar jet in the radio mode while a
sink particle with $\chi>0.01$ heats the surrounding gas in the quasar mode.

\subsection{Host Galaxies and Descendant Links}\label{sec:host_links}

The FoF halo and physically self-bound (PSB) galaxy catalogues of \citet{Lee2021} identify
the galaxy which usually contains each SMBH. For every close active pair, we
record which of three mutually exclusive cases applies: whether the two
SMBHs reside in one PSB galaxy, two different PSB galaxies within one FoF halo, or two
different FoF halos. We also record the stellar and gas masses assigned to
each PSB galaxy. Direct host assignments are available at all 17 outputs with AGN
catalogues.

Forward in time we track the two host PSB galaxies for each SMBH pair and record
when the two galaxies merge into one. Because HR5 provides galaxy catalogues at only 129
outputs, the galaxy merger event can be placed only between two consecutive galaxy catalogues. We
therefore report that interval rather than a single time. Pairs have no measured merger
time if two host galaxies remain separate until $z=0.625$.

FABLE is a suite of cosmological hydrodynamic simulations which follows galaxy
formation with calibrated stellar and AGN feedback in a periodic box with a side
length of $L_{\rm side}=100\,h^{-1}\,\mathrm{cMpc}$ \citep{Henden2018}. Down to
$z=0$ the suite saves both black hole particles in every numerical merger
\citep{Buttigieg2025}. We therefore use FABLE as the external reference for the
timing of galaxy mergers and reproduce the FABLE selection as closely as the two
catalogues allow.

For fair comparison with FABLE, both SMBHs must satisfy
$M_{\rm BH}\geq10^{6}\,M_\odot$. Each PSB galaxy must also reach the stellar mass
of 100 FABLE stellar particles. A FABLE stellar particle has a mass of
$6.4\times10^{6}h^{-1}\,M_\odot$, which correspondingly sets the limit at
$9.43\times10^{8}\,M_\odot$ for the Hubble parameter $h=0.679$ adopted in
FABLE~\citep{Buttigieg2025}. HR5 measures the total stellar mass assigned to a PSB
galaxy while FABLE measures the stellar mass within twice the stellar
half-mass radius. We therefore refer to the HR5 selection as a mass analogue
rather than an identical selection. As an alternative to the FABLE mass
analogue, we also require at least 100 directly counted stellar particles in
each HR5 galaxy.

\subsection{Masses of Removed SMBHs and Mass Ratios}

At each output, the HR5 histories record the precise positions 
and velocities of all SMBHs. In the HR5 simulation, two SMBHs 
are numerically merged when their spatial separation falls below 
$4\Delta x$ (where $\Delta x$ denotes the local physical cell resolution) 
and their relative velocity drops below the two-body escape speed 
\citep{Lee2021}. Following this algorithmic criteria, the simulation 
maintains the more massive SMBH, updates it with the combined mass, and 
permanently deletes the less massive companion. However, the saved 
histories do not explicitly identify which surviving primary actually 
swallowed the removed SMBH. For each numerical removal (hereafter, it is 
referred to as a possible binary capture) we record the final mass 
$M_{\rm rem}$ of the removed SMBH and search the subsequent output to 
identify the surviving SMBH most likely to have swallowed it. The 
detailed criteria for this assignment are outlined in 
Section~\ref{sec:receiver_association}. We order the two SMBHs of the 
resulting candidate pair such that $m_1\geq m_2$, defining the mass 
ratio as
\begin{equation}
q\equiv\frac{m_2}{m_1}.
\label{eq:mass_ratio}
\end{equation}

\begin{figure}
\centering
\includegraphics[width=\columnwidth]{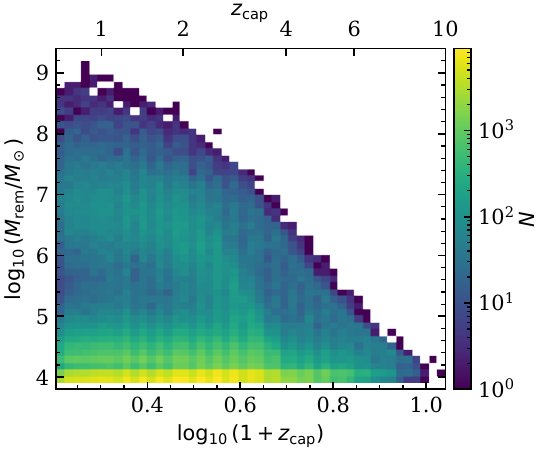}
\caption{Number of possible binary captures identified from the sink particle
histories of Horizon Run 5 in equal intervals of $\log_{10}(1+z_{\rm cap})$ and
logarithmic $M_{\rm rem}$, where $z_{\rm cap}$ is the redshift of the first
output from which the removed SMBH is absent. The upper horizontal axis
indicates the corresponding redshift. The mass $M_{\rm rem}$ is taken from the
final record of each removed SMBH. Each possible binary capture represents a
resolution-scale algorithmic event rather than a verified physical SMBH
coalescence.}
\label{fig:capture_population}
\end{figure}

Throughout the sampled redshift interval, the removed SMBHs predominantly 
remain close to their initial seed mass, as Figure~\ref{fig:capture_population} shows. The median value of $M_{\rm rem}$ 
is $1.09\times10^{4}\,M_{\odot}$, with the central 68 percent interval 
spanning from $1.01\times10^{4}\,M_{\odot}$ to $2.92\times10^{4}\,M_{\odot}$. 
At lower redshifts, the upper bound of this distribution rises in 
Figure~\ref{fig:capture_population} as some SMBHs manage to accumulate mass via gas accretion or prior binary 
captures before their ultimate removal.

The resulting mass-ratio distribution broadly bifurcates into unequal-mass 
and near-equal-mass systems. All bivariate mass quantities discussed in 
this section are derived from a robust sample of 441,067 mask-free removed SMBHs 
where both members possess a strictly positive recorded mass. The median 
mass ratio stands at $q=0.111$, while the central 68 percent interval spans 
an expansive range from $1.38\times10^{-3}$ to $0.802$. This broad interval 
encompasses both extreme mass-ratio pairs (where seed-mass SMBHs are 
assigned to fully grown primaries) and near-equal-mass mergers. Consequently, 
applying a threshold strictly on $M_{\rm rem}$ fails to isolate a population 
with a uniform mass-ratio distribution. Furthermore, unlike the intrinsic 
quantity $M_{\rm rem}$, the derived mass ratio inherently depends on the 
heuristic assignment of the primary detailed in Section~\ref{sec:receiver_association}.

\begin{figure}[thp]
\centering
\includegraphics[width=\columnwidth]{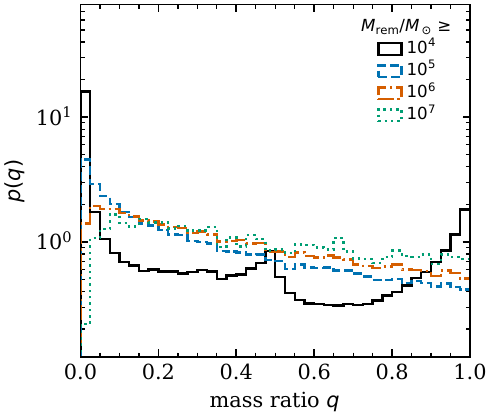}
\caption{Probability density function of the mass ratio for candidate SMBH 
pairs, constructed by associating removed sink particles with heuristically 
assigned primaries. Each distribution covers the full redshift interval 
and applies one of four distinct mass thresholds for the removed SMBH.}
\label{fig:capture_mass_ratio}
\end{figure}

The mass-ratio distribution exhibits three features driven directly
by the seed mass scale. A distinct peak at $q\simeq1$ accounts for 11.3 
percent of the events. Within this subset, 89 percent of the SMBHs fall 
within 1.5 times the seed mass of $10^{4}\,M_{\odot}$. This peak therefore 
predominantly collects primordial pairs in which neither SMBH has accreted 
appreciably since formation. Conversely, the heavy tail at $q<0.01$ 
encompasses 33.8 percent of the events. In this extreme regime, the 
removed SMBH lingers at the seed scale with a median mass of 
$1.08\times10^{4}\,M_{\odot}$, whereas the assigned primary boasts a median 
mass of $9.58\times10^{6}\,M_{\odot}$---a disparity indicative of scenarios 
where a newly injected seed is planted in the immediate vicinity of a 
pre-existing, fully grown SMBH. The third feature is the secondary peak
at $q\simeq0.5$ in Figure~\ref{fig:capture_mass_ratio}. The interval
$0.46\leq q<0.54$ holds 22,355 events, about 6,300 more than the mean of
the two adjacent intervals of the same width. In 68 percent of these
events the primary mass lies between 1.8 and 2.4 times the seed mass, against
30 percent in the adjacent intervals. In 78 percent of these events, the
removed SMBH remains within 1.5 times the seed mass. The peak therefore consists of seeds
assigned to a primary of about twice the seed mass, which has already
absorbed one other seed or doubled its mass by accretion. The peak vanishes
for $M_{\rm rem}\geq10^{5}\,M_\odot$, where the same interval holds 2,075
events against a mean of 2,141 in the adjacent intervals. Raising the $M_{\rm rem}$ threshold
effectively trims this seed population from all three features, driving the
median mass ratio up from 0.111 to 0.405 as the cut shifts from 
$M_{\rm rem}\geq10^{4}\,M_{\odot}$ to $M_{\rm rem}\geq10^{7}\,M_{\odot}$. 
In an exceptional 185 events, the potential primary only first appears in 
the exact output that records the removal. Because these two SMBHs never 
coexist in a shared output with valid masses, their mass ratio remains 
undefined. These anomalous events, constituting a mere 0.04 percent of the 
mask-free sample, are rigorously excluded from both the mass-ratio 
distribution and Figure~\ref{fig:capture_mass_ratio}.

Figure~\ref{fig:capture_population} shows the two-dimensional distribution
of $M_{\rm rem}$ and the redshift $z_{\rm cap}$ of output $i$, the first
output from which the removed SMBH is absent. The cosmic time of this output
is the upper bound of the interval in Equation~\ref{eq:capture_time_bracket}. The
rate of these possible binary captures is defined in
Equation~\ref{eq:capture_rate} and presented in Section~\ref{sec:rates}. Furthermore, 
Figure~\ref{fig:capture_mass_ratio} demonstrates how the mass-ratio 
probability density function evolves under varying thresholds of $M_{\rm rem}$. 
By construction, each curve integrates over the entire redshift interval 
and normalizes to unity across the plotted domain.

\section{Possible Binary Captures from Numerical Removal of Sink Particles}\label{sec:catalogue}

Because the HR5 simulation does not output detailed metadata during runtime 
merger events, the discrete evolutionary histories of the sink particles 
fail to explicitly specify the true partner in a binary capture. 
To bridge this gap, this section describes how to link an  SMBH to every numerically 
removed SMBH and subsequently evaluates the resulting candidate pairs in 
phase space. While these histories reliably dictate the total number of 
numerical removals and temporally bound each event between two consecutive 
outputs, they remain inherently insufficient to definitively prove that the 
algorithmically assigned SMBH was the actual binary partner.

\subsection{Evolution Histories of Sink Particles}

At each output, the sink particle catalogue logs the unique 
identifier, mass, position, and velocity of every active SMBH. Over 
the entire course of the HR5 simulation, a total of 1,688,677 sink 
particles are generated, of which 899,562 survive until the final 
output at $z=0.625$. Consequently, approximately 47 percent of the 
created sink particles are missing prior to the end of simulation run. Our saved histories successfully identify 576,278 out of the 
789,115 total removals (73.0 percent) occurring between consecutive 
outputs. The remaining fraction consists of ephemeral sink particles 
that are both created and numerically deleted within a single 
interval between outputs.

Because every rate presented in this paper exclusively incorporates 
these resolved removals, our derived volume-averaged rates must be 
interpreted as strictly conservative lower limits. Sink particles that 
vanish within a single output interval have negligible time to accrete 
mass and are presumably consumed almost immediately by a more massive 
neighbor; thus, they are predominantly seed-mass objects embedded in 
dense environments. Naturally, this statistical deficit is most 
pronounced across the sparsest output intervals. Ultimately, each 
catalogued removal spans a discrete temporal interval rather than 
being pinpointed to an instantaneous cosmic time.

\subsection{Assignment of a Surviving SMBH}\label{sec:receiver_association}

For every SMBH present at output $i-1$ but numerically absent in the 
subsequent output $i$, we must heuristically identify the surviving 
primary SMBH most likely to have swallowed it during the intervening 
interval. We initiate this search among the SMBHs active at output $i$, 
radiating outward from the exact position of the removed SMBH recorded 
at output $i-1$. This search radius expands in increments of 
$0.002\,\mathrm{cMpc}$ up to a maximum of $0.5\,\mathrm{cMpc}$. Because 
the HR5 algorithm processes a sub-grid binary capture by explicitly 
deleting the less massive companion and transferring its mass to the 
primary, any viable potential primary must inherently satisfy:
\begin{equation}
M_{\rm surv}^{i}\geq 2M_{\rm rem}^{i-1}.
\label{eq:surviving_mass_condition}
\end{equation}
Should multiple candidate SMBHs satisfy Equation~\ref{eq:surviving_mass_condition}, 
we deliberately designate the most massive one as the primary, adopting 
this as our \textit{fiducial} assignment rule. Notably, while the 
mass ratio $q$ and all associated phase-space quantities are rigorously 
evaluated at output $i-1$ (the last common output containing both 
objects), the calculated spatial separation bridges the coordinates of 
the removed SMBH at output $i-1$ and the assigned primary at output $i$. 
Furthermore, while the internal HR5 runtime limits captures to pairs 
where the relative speed falls below the escape velocity, no such 
kinematic filter is imposed during our post-processing primary selection.

The temporal ordering defines the information available for every event. The
numerical removal occurs at an unresolved time
\begin{equation}
t_{i-1}<t_{\rm cap}\leq t_i,
\label{eq:capture_time_bracket}
\end{equation}
where $t_i$ denotes the time of output $i$. We first identify a sink particle
that disappears across this interval, associate it with an eligible survivor at
output $i$, and then evaluate the mass ratio and phase-space quantities at the
last common output $i-1$. This procedure brackets a numerical removal and
constructs a possible binary capture. It neither resolves the orbit during the
output interval nor calculates a delay to physical coalescence.

Crucially, our macroscopic search radius vastly exceeds the microscopic 
sub-grid scale where HR5 physically executes a sink particle removal. 
HR5 restricts actual algorithmic captures to separations within $4\Delta x$ 
(approximately $4\,\mathrm{pkpc}$). In stark contrast, our assigned 
primaries exhibit a median separation of $55.6\,\mathrm{ckpc}$ (equivalent 
to $16\,\mathrm{pkpc}$ at the event epoch). A mere 5.5 percent of these 
assignments fall strictly within the $4\,\mathrm{pkpc}$ capture zone, and 
only 29 percent lie within $10\,\mathrm{pkpc}$. Because the algorithmically 
assigned primary frequently diverges from the actual physical swallower, 
the current histories cannot explicitly quantify the resulting contamination 
rate. Thus, the phase-space evaluation detailed in 
Section~\ref{sec:receiver_validation} serves primarily to test the robustness 
of our assignment implementation rather than determining the intrinsic 
catalogue contamination.

Merely tweaking the selection criteria among potential primaries does 
not alleviate this fundamental ambiguity. For instance, across the 1,567 
removals bracketed between $z=2.86$ and $z=2.85$, selecting the closest 
candidate yields the exact same fiducial primary in 99.9 percent of the 
events. Similarly, prioritizing the candidate whose mass increment best 
matches the removed mass agrees with the fiducial choice in 99.8 percent 
of cases. Even artificially truncating the search radius to $50\,\mathrm{pkpc}$ 
or $10\,\mathrm{pkpc}$ alters the primary designation for fewer than 0.5 
percent of the sample, leaving the overarching mass-ratio distribution 
completely unperturbed. 

The true ambiguity lies not in our heuristic ranking, but in whether 
the actual physical partner is even available for selection. Truncating 
the search strictly at $4\,\mathrm{pkpc}$ recovers the fiducial primary 
for only 51.9 percent of the events, simply because no viable candidate 
exists within that radius for the remaining 41.4 percent of the removals. 
This deficit implies two possibilities: either the interacting SMBHs 
migrated beyond $4\,\mathrm{pkpc}$ during the output interval, or the 
true capture partner entirely eludes our search parameters. The current 
discrete histories cannot disentangle these two scenarios.

Because this assignment protocol operates solely across two consecutive 
outputs and lacks a runtime registry of the exact SMBH satisfying the 
internal binary-capture criteria, we strictly classify these inferred 
events as \textit{possible binary captures}. This precise terminology 
deliberately separates our heuristically assigned pairings from directly 
recorded binary captures or genuine physical coalescences.

\subsection{Phase Space Diagnostics of the Assigned Pairs}\label{sec:receiver_validation}

To evaluate their kinematic viability, we trace each assigned primary 
back to output $i-1$, the last output co-inhabited by the removed SMBH. 
At this last common output, the candidate pair exhibits a spatial 
separation $r$ and a relative speed $v_{\rm rel}$. The mutual two-body 
escape velocity is formulated as:
\begin{equation}
v_{\rm esc}=\left[\frac{2G(M_{\rm rem}^{i-1}+M_{\rm surv}^{i-1})}{r}\right]^{1/2},
\label{eq:escape_speed}
\end{equation}
where both masses are strictly evaluated at the pre-merger output $i-1$. 
We then test whether the candidate pair adheres to the bound condition 
$v_{\rm rel}\leq v_{\rm esc}$. However, this post-processing comparison 
inherently cannot reproduce the instantaneous, sub-grid capture decisions 
executed dynamically during the simulation. Specifically, the separation 
at the last common output reveals a median of $4.62\,\mathrm{pkpc}$ and 
a central 68 percent interval extending from 2.43 to $12.45\,\mathrm{pkpc}$, 
coupled with a high median relative speed of $216\,\mathrm{km\,s^{-1}}$.

\begin{figure*}
\centering
\includegraphics[width=0.92\textwidth]{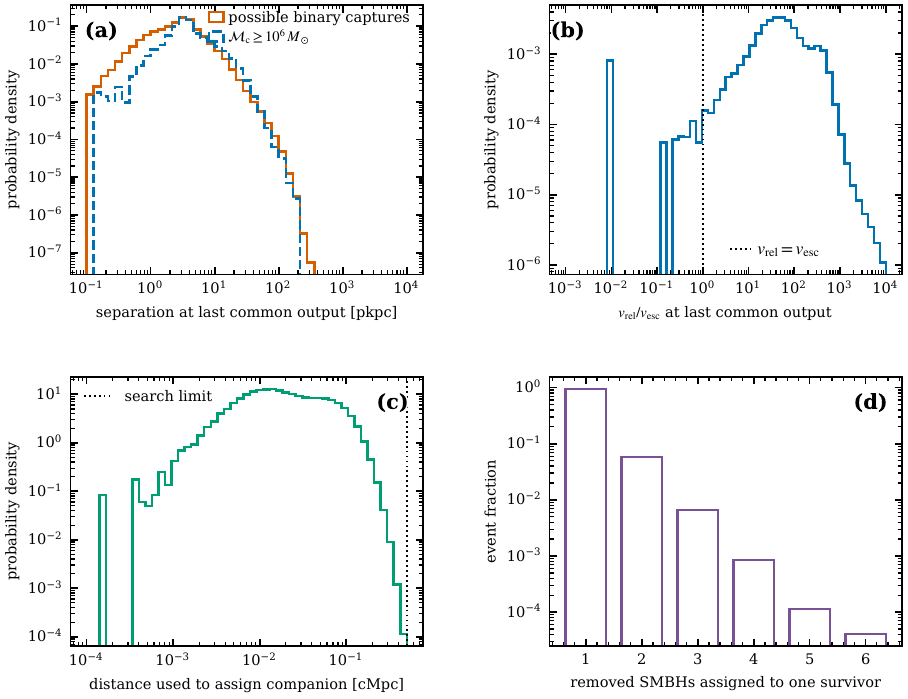}
\caption{Tests in phase space for the possible binary captures identified from
the numerical removal of sink particles. Panel (a) shows the distribution of
separations at the last
output in which both SMBHs remain. Panel (b) compares the relative speed with
the two-body escape speed at the same output. Panel (c) shows the distance
between the removed SMBH at the last resolved output and the assigned primary at the following output. Panel (d) gives the fraction of removed SMBHs
that share their assigned surviving SMBH with a given number of other removed
SMBHs in the same output. The first bar therefore holds the removals that are
the only one assigned to their survivor. The second curve in panel (a) holds the
subset whose chirp mass, formed from the two masses at the last common output,
reaches $10^{6}\,M_\odot$.}
\label{fig:receiver_validation}
\end{figure*}

Consequently, a staggering majority fail this kinematic filter. Out of 
441,251 possible binary captures with finite positions and velocities 
inside the mask, a mere 26 pairs successfully satisfy 
$v_{\rm rel}\leq v_{\rm esc}$. This astronomical failure rate is physically 
expected; two isolated seed-mass point particles separated by several 
kiloparsecs generate a negligible escape velocity of order 
$1\,\mathrm{km\,s^{-1}}$, leaving them completely devoid of the gravitational 
binding energy required to resist the macroscopic kinematic motions 
imposed by their host galaxies. Thus, this phase-space test aggressively 
rejects pairs regardless of whether the two SMBHs actually share a 
common galactic nucleus. We explore the quantitative implications of 
this limitation in Section~\ref{sec:discussion}. Ultimately, we treat 
this comparison as an extreme diagnostic of the assigned pairs' dynamical 
state, rather than a definitive proof of assignment accuracy, noting 
that every candidate pair inherently satisfies the fiducial mass and 
search-distance criteria by construction. Table~\ref{tab:receiver_validation} 
summarizes the outcomes of these tests, while Figure~\ref{fig:receiver_validation} 
illustrates the comprehensive distributions of spatial separation, 
relative speed, assignment distance, and the multiplicity of removed SMBHs 
assigned to a single survivor.

To perform a direct cross-check of our heuristic assignment, we require 
the fully unreduced HR5 SMBH catalogues bridging two consecutive coarse 
timesteps. Fortunately, the archive preserves these exhaustive catalogues 
for the interval between $z=2.86$ and $z=2.85$, as well as across seven 
continuous outputs spanning $9.3\leq z\leq 13.6$ (which capture one 
additional removal). Reconstructing the assignments for the 1,568 removals 
in these intervals using only the comprehensive catalogues recovers the 
exact primary logged in the merger tree for 100 percent of the events 
inside the mask, and for 99.9 percent globally (with the sole exception 
residing outside the mask). While this exquisite agreement robustly 
validates our implementation logic at these specific epochs, it cannot 
be blindly extrapolated to guarantee purity across the wider, less 
resolved temporal gaps of the remaining simulation intervals.

\begin{table*}
\centering
\caption{Tests applied to the possible binary captures identified from the
numerical removal of sink particles.}
\label{tab:receiver_validation}
\begin{tabular}{lr}
\hline
Measurement & Value \\
\hline
Numerical removals of sink particles inside the mask & 441,252 \\
Pairs with finite positions and velocities & 441,251 \\
$M_{\rm surv}(i)\geq2M_{\rm rem}(i-1)$ & 100.0 percent \\
Distance used for assignment $\leq0.5\,\mathrm{cMpc}$ & 100.0 percent \\
$v_{\rm rel}\leq v_{\rm esc}$ at output $i-1$ & 0.00589 percent \\
Removals that share their survivor with another removal in one output & 6.54 percent \\
Median separation at the last common output & $4.62\,\mathrm{pkpc}$ \\
Median distance used to assign a primary & $0.0556\,\mathrm{cMpc}$ \\
\hline
\end{tabular}
\end{table*}

\section{Possible Binary Captures in Horizon Run 5}\label{sec:rates}

\subsection{Redshift Evolution of SMBH Seeds and Possible Binary Captures}

\begin{figure*}
\centering
\includegraphics[width=\textwidth]{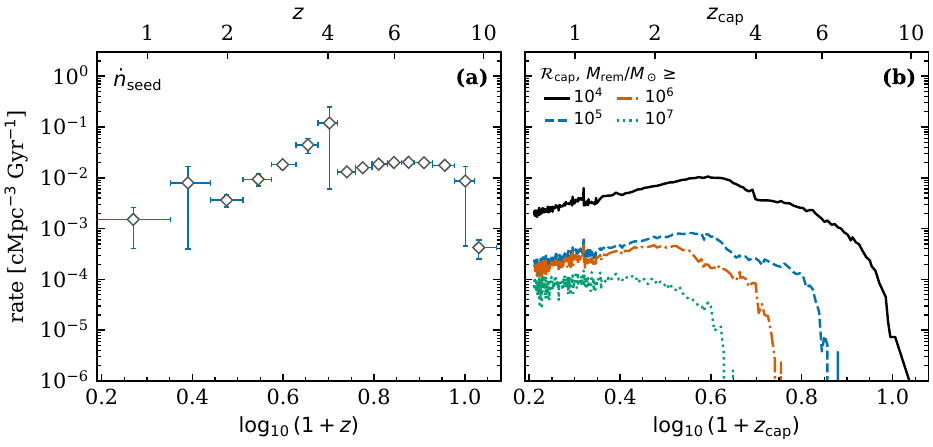}
\caption{Comoving rates of SMBH seeding and of possible binary captures in
HR5, in the same unit. Panel (a) shows the rate $\dot n_{\rm seed}$ of
Equation~\ref{eq:seed_birth_rate} at which HR5 introduces SMBH seeds between
consecutive outputs. Horizontal bars mark the redshift intervals, and vertical
bars denote the 1$\sigma$ dispersion among the rates measured from individual
pairs of outputs within each interval, truncated below where the dispersion
exceeds the mean. Panel (b) shows the volume-averaged capture rate
$\mathcal{R}_{\rm cap}$ of Equation~\ref{eq:capture_rate} for four thresholds
in the mass of the removed SMBH as a function of $\log_{10}(1+z_{\rm cap})$.
The upper horizontal axes indicate the corresponding redshift. Each possible
binary capture represents a resolution-scale algorithmic event rather than a
verified physical SMBH coalescence.}
\label{fig:seed_birth}
\end{figure*}

The HR5 simulation initializes every SMBH as a sink particle with a 
baseline seed mass of $10^{4}\,M_{\odot}$. An SMBH that remains resolved 
can subsequently accrue mass either via continuous gas accretion or by 
absorbing a less massive sink particle during an algorithmic numerical 
capture. For any given interval between consecutive outputs $i-1$ and $i$, 
we define the comoving volumetric birth rate of newly injected seeds as
\begin{equation}
\dot n_{{\rm seed}}^i=\frac{N_{{\rm seed}}^i}
{V_{\rm HR5}\Delta t_i},
\label{eq:seed_birth_rate}
\end{equation}
where $N_{{\rm seed}}^i$ denotes the total number of seeds introduced 
during the interval, $V_{\rm HR5}$ represents the effective comoving 
volume of the high-resolution region, and $\Delta t_i$ is the elapsed 
source-frame time. As illustrated in Figure~\ref{fig:seed_birth}(a), the 
mean birth rate across redshift bins peaks at 
$0.120\,\mathrm{cMpc^{-3}\,Gyr^{-1}}$ near $z=4.03$. 
Crucially, the maximum adaptive mesh refinement level in HR5 is programmed 
to increase at predetermined expansion factors, and this pronounced peak 
near $z=4$ coincides exactly with one such resolution transition. 
Consequently, this surge in the seeding rate is partially an artifact 
of the enhanced numerical resolution rather than a purely physical 
phenomenon. Following this peak, the volumetric formation rate of new 
seed black holes rapidly declines, even as the pre-existing SMBH 
population continues to vigorously accrete mass.

Let $N_{{\rm cap}}^i$ denote the total number of possible binary captures 
heuristically identified between outputs $i-1$ and $i$. We formulate the 
corresponding volume-averaged capture rate as
\begin{equation}
\mathcal{R}_{{\rm cap}}^i=\frac{N_{{\rm cap}}^i}
{V_{\rm HR5}\Delta t_i}.
\label{eq:capture_rate}
\end{equation} 
In this formulation, each inferred capture event is uniformly attributed 
to the entire temporal interval bridging outputs $i-1$ and $i$. We 
reiterate that this rate strictly quantifies possible binary captures 
inferred from the algorithmic removal of sink particles; it does not 
measure genuine physical SMBH coalescences. For a removed mass threshold 
of $M_{\rm rem}\geq10^{4}\,M_{\odot}$, the mask-free rate peaks at 
$1.07\times10^{-2}\,\mathrm{cMpc^{-3}\,Gyr^{-1}}$ at $z=2.92$ 
(see Figure~\ref{fig:seed_birth}(b)). Across the entire sampled 
redshift range, this mask-free selection encompasses 441,252 possible 
binary captures out of the 576,278 total resolved numerical removals. 
Because any SMBH that both spawns and vanishes within a single 
inter-output interval remains entirely invisible to our discrete detection 
pipeline, its removal cannot contribute to $N_{{\rm cap}}^i$. Consequently, 
this calculated rate serves as a strict lower limit, as previously 
established in Section~\ref{sec:catalogue}.

Ultimately, the populations measured by these rates are deeply governed 
by both the internal black hole seeding prescription and the sub-grid 
capture radius. Because the vast majority of numerically removed SMBHs 
linger near their initial seed mass, these ungrown seeds overwhelmingly 
dominate the baseline rate for $M_{\rm rem}\geq10^{4}\,M_{\odot}$. For 
analyses targeting the massive binaries typically selected by electromagnetic 
or gravitational-wave observatories, a significantly higher mass threshold 
is mandatory. Applying a stricter cut of $M_{\rm rem}\geq10^{6}\,M_{\odot}$ 
yields a refined selection of 22,395 events. Under this threshold, the 
capture rate peaks at $4.79\times10^{-4}\,\mathrm{cMpc^{-3}\,Gyr^{-1}}$ 
near $z\simeq1.09$---a value roughly a factor of 22 lower than the baseline 
maximum, and occurring at a markedly later cosmic epoch.

The underlying seeding prescription also imprints itself on the redshift 
of the peak capture rate. As previously noted, the SMBH seed formation 
rate in HR5 hits its maximum near $z\simeq4$, artificially boosted by a 
mesh refinement transition. The baseline capture rate subsequently peaks 
at $z=2.92$, trailing this seeding surge by approximately $0.69\,\mathrm{Gyr}$. 
This delay suggests that the baseline peak may partially reflect a 
delayed echo of the HR5 seed injection rather than representing a genuine 
epoch of enhanced physical pairing. Even the more massive 
$M_{\rm rem}\geq10^{6}\,M_{\odot}$ selection, which peaks at $z\simeq1.09$, 
lies uncomfortably close to another refinement transition at $z\simeq1.5$. 
Thus, this refined selection is not entirely immune to similar numerical 
artifacts.

Fortunately, the recorded histories allow us to directly address this 
ambiguity. By measuring the elapsed time between the estimated seed formation epoch
and the subsequent numerical removal of every SMBH, we find a median survival 
interval of $1.31\,\mathrm{Gyr}$. A mere 4.0 percent of the removals occur 
within $0.1\,\mathrm{Gyr}$ of the SMBH's initial injection, confirming that 
the removed SMBHs are overwhelmingly not newly minted objects. In fact, 
a rigorously filtered sample that entirely excludes lifetimes below 
$0.1\,\mathrm{Gyr}$ retains its peak exactly at $z=2.92$. Even imposing a 
severe $0.5\,\mathrm{Gyr}$ lifetime threshold discards only a fifth of 
the sample and merely shifts the peak slightly to $z=2.74$. We can thus 
confidently conclude that this peak predominantly marks the numerical 
pairing of SMBHs that have already evolved over a substantial fraction 
of the universe's age. Nevertheless, we caution that this peak remains 
fundamentally tied to the numerical prescription, as the algorithmic 
capture radius scales with the local grid refinement and a formal 
resolution convergence study is currently unavailable.

\begin{figure*}
\centering
\includegraphics[width=\textwidth]{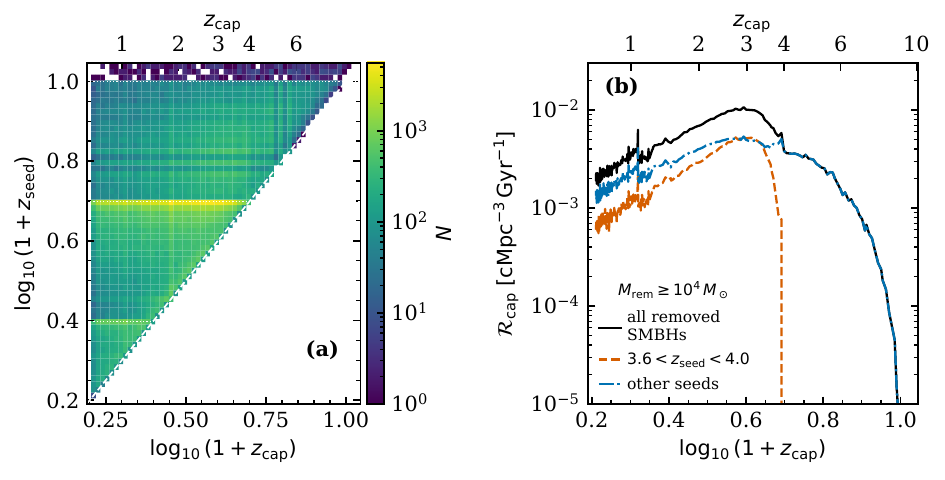}
\caption{Seed formation and numerical removal of SMBHs outside
the zoom-boundary mask, which excludes regions contaminated by low-resolution
particles. Panel (a) shows the number of SMBHs as a function of the numerical
removal redshift $z_{\rm cap}$ and the estimated seed formation epoch
$z_{\rm seed}$. We estimate the seed formation epoch from the earliest output
containing each SMBH and assign the removal redshift to the output immediately
following its last recorded presence. These output-based estimates do not give
the exact times of seed formation and removal.
The dashed line marks $z_{\rm seed}=z_{\rm cap}$ and the dotted lines mark the
increases of the maximum refinement level at $z=9$, 4, and 1.5. Panel (b)
separates the contributions to the capture rate of Equation~\ref{eq:capture_rate}
for $M_{\rm rem}\geq10^{4}\,M_\odot$ from SMBHs with estimated seed formation epochs between
$z=4.0$ and 3.6, immediately after the refinement transition at $a=0.2$, and
from all other SMBHs in the sample.}
\label{fig:seed_capture_redshift}
\end{figure*}

The lifetimes alone do not show whether seeds formed during the refinement
transition make an unusually large contribution to the capture peak. To
investigate this, we estimate the seed formation epoch, $z_{\rm seed}$,
from the earliest output containing each removed SMBH. Figure~\ref{fig:seed_capture_redshift} compares
this redshift with $z_{\rm cap}$.

The transition at $a=0.2$ is clearly visible in the distribution of estimated seed formation epochs. At $4.07\leq z\leq5.2$, between 2,000 and 4,000 of the removed
SMBHs are assigned a seed formation epoch in each output. This number jumps to 68,708 at
$z=3.992$, the first output after the maximum refinement level increases.
It then returns to the earlier level over the next five outputs.

In total, 170,371 of the 441,252 numerically removed SMBHs outside the
zoom-boundary mask (39 percent) have estimated seed formation epochs between $z=4.0$ and $z=3.6$. These SMBHs account for 51 percent of the
possible binary captures near the peak, at $2.70\leq z_{\rm cap}\leq3.15$,
and 34--47 percent at lower redshifts. Excluding them reduces the peak rate
by half, to $5.37\times10^{-3}\,\mathrm{cMpc^{-3}\,Gyr^{-1}}$, while the
peak remains at $z=2.92$. Thus, seeds associated with the refinement
transition roughly double the peak rate, but excluding them does not shift
the peak redshift.

The later transition at $a=0.4$ produces a weaker band at
$z_{\rm seed}\simeq1.5$ in Figure~\ref{fig:seed_capture_redshift}(a). At
this transition, the number of seeds assigned to each output increases from
about 900 to 5,472.

As anticipated by hierarchical structure formation, the peak redshift of 
the capture rate systematically shifts toward later epochs as the removed 
mass threshold increases. The peak occurs at $z=2.56$ for 
$M_{\rm rem}\geq10^{5}\,M_{\odot}$, and drops significantly to $z\simeq1.09$ 
for both the $10^{6}\,M_{\odot}$ and $10^{7}\,M_{\odot}$ selections. 
This delayed maximization for increasingly massive populations is in 
excellent agreement with the standard paradigm of hierarchical black 
hole growth.

\subsection{Growth of the SMBH Population}

\begin{figure}
\centering
\includegraphics[width=\columnwidth]{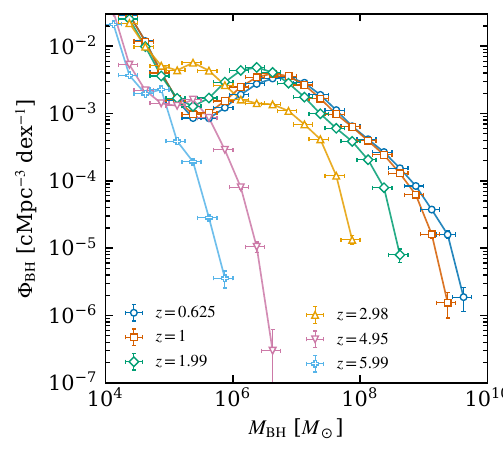}
\caption{Mass functions of the HR5 SMBHs evaluated at six representative 
redshifts. Lines connect the measured data points at each output. Vertical 
bars denote the standard deviation derived from 100 bootstrap resamplings, 
while horizontal bars indicate the full width of each logarithmic mass bin.}
\label{fig:mass_functions}
\end{figure}

The active SMBH population in HR5 is a dynamic composite of freshly 
injected seeds and older SMBHs that have steadily accreted mass via 
ambient gas or the numerical capture of sibling sink particles. We define 
the differential mass function of these SMBHs as
\begin{equation}
\Phi_{\rm BH}(M,z)\equiv\frac{dN_{\rm BH}}
{V_{\rm HR5}\,d\log_{10}M_{\rm BH}}.
\label{eq:black_hole_mass_function}
\end{equation}
As depicted in Figure~\ref{fig:mass_functions}, the mass function 
exhibits a dominant spike near the $10^{4}\,M_{\odot}$ seed mass at early 
epochs. As the redshift decreases, a robust high-mass tail naturally 
emerges and becomes increasingly populated. By the final output at $z=0.625$, the most 
massive populated bin extends to approximately $10^{9.6}\,M_{\odot}$, 
anchored by the single most massive SMBH weighing $5.39\times10^{9}\,M_{\odot}$. 
It is important to note that this discrete mass function holistically 
tracks both growth channels, intrinsically combining the contributions 
from continuous gas accretion and discrete numerical captures.

\begin{figure}
\centering
\includegraphics[width=\columnwidth]{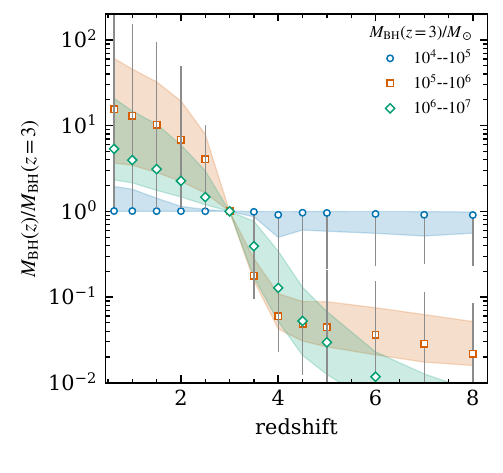}
\caption{Evolutionary mass histories of individual SMBHs, normalized by 
their respective masses at $z=3$, categorized into three mass-selected 
subsamples. Symbols pinpoint the median growth trajectories. Darkly shaded 
regions enclose the central 68 percent confidence interval, while the 
vertical bars span the central 95 percent interval.}
\label{fig:mass_growth}
\end{figure}

Individual SMBHs traverse a highly diverse spectrum of evolutionary mass 
tracks. To illustrate this, we classify SMBHs based on their mass at 
$z=3$ and extract a fixed, random two-percent subsample to populate 
Figure~\ref{fig:mass_growth}. The median fractional growth, defined as 
$M_{\rm BH}(z=0.625)/M_{\rm BH}(z=3)$, is a mere 1.01 for the lowest-mass 
bin ($10^{4}\,M_{\odot}\leq M_{\rm BH}<10^{5}\,M_{\odot}$). This growth 
metric leaps to 15.57 for the intermediate bin 
($10^{5}\,M_{\odot}\leq M_{\rm BH}<10^{6}\,M_{\odot}$), before moderating 
to 5.36 for the most massive bin 
($10^{6}\,M_{\odot}\leq M_{\rm BH}<10^{7}\,M_{\odot}$). Because these 
three subsets capture SMBHs at fundamentally different evolutionary 
stages at $z=3$, these final-to-initial mass ratios should not be 
misconstrued as direct rankings of their intrinsic accretion efficiencies.

Instead, this differential growth is deeply tied to the markedly distinct 
host-galaxy environments inhabited by the SMBHs in these three mass tiers. 
At $z=3.394$, the median host stellar mass escalates from 
$2.4\times10^{8}\,M_{\odot}$ for the lowest-mass SMBHs, to 
$1.5\times10^{9}\,M_{\odot}$ and $4.8\times10^{9}\,M_{\odot}$ for the 
progressively more massive samples. Concurrently, the median total host 
mass climbs from $3.4\times10^{10}\,M_{\odot}$ to $2.6\times10^{11}\,M_{\odot}$. 
Across this same mass sequence, the median SMBH multiplicity within the 
host Friends-of-Friends (FoF) halos increases from one to three, while 
the host gas-to-stellar mass ratio drops significantly from 15.3 to 5.0. 
These trends construct a clear physical picture: SMBHs lingering near 
the seed mass at $z=3$ typically occupy low-mass, heavily gas-dominated 
hosts situated in sparse environments lacking potential capture companions. 
In stark contrast, the already-grown SMBHs anchor massive hosts in denser 
cosmic web nodes, offering both an abundant gas reservoir and numerous 
companions for numerical capture. Therefore, the heterogeneous mass growth 
observed after $z=3$ is primarily a manifestation of these divergent 
environmental conditions, rather than an intrinsic variation in accretion 
efficiency under identical physical settings.

\begin{figure}
\centering
\includegraphics[width=\columnwidth]{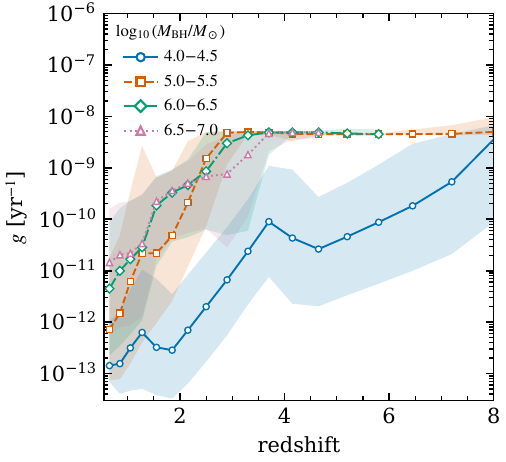}
\caption{Positive fractional rate of SMBH mass growth evaluated between 
consecutive simulation outputs across four distinct mass intervals. 
Solid curves trace the median growth rates, while the shaded regions 
enclose the central 68 percent interval.}
\label{fig:growth_rate}
\end{figure}

To rigorously quantify the instantaneous mass gain of SMBHs between two 
consecutive outputs, we define the positive fractional growth rate as
\begin{equation}
g_i = \frac{1}{\Delta t_i} \left(\frac{M_{{\rm BH}}^{i+1}}{M_{{\rm BH}}^i}-1\right).
\label{eq:fractional_growth_rate}
\end{equation}
Because the discrete simulation histories log only the net mass variation, 
we cannot cleanly disentangle continuous gas accretion from the instantaneous 
mass jumps caused by the numerical capture of another sink particle. 
Consequently, the derived rate $g_i$ inherently aggregates both growth 
channels. Figure~\ref{fig:growth_rate} reveals that for the three mass 
bins above $10^{5}\,M_{\odot}$, the median fractional growth rates cluster 
tightly around $4.9\times10^{-9}\,\mathrm{yr^{-1}}$ at early epochs 
($z\simeq4.15$). By $z\simeq1.05$, however, these corresponding medians 
plummet below $2.2\times10^{-11}\,\mathrm{yr^{-1}}$. This steep secular 
decline, coupled with the increasingly broad percentile bands, vividly 
illustrates a cosmological transition from rapid, uniform SMBH growth at 
high redshift to a highly stochastic and heterogeneous growth regime at 
later epochs.

Intriguingly, for $z>3.5$, the growth rates for all three mass intervals 
above $10^{5}\,M_{\odot}$ strictly converge to an identical median value. 
This tight convergence serves as a powerful diagnostic of the underlying 
physical mechanism driving the growth. A classical Bondi-Hoyle-Lyttleton 
accretion rate scales as $M_{\rm BH}^{2}$, which would force the fractional 
rate $g$ to scale linearly with $M_{\rm BH}$, thereby vertically separating 
these mass bins by two full orders of magnitude. Instead, the measured 
medians differ by less than a mere 0.05 dex throughout $3.5<z<4.9$. This 
mass-invariant behavior is the absolute hallmark of accretion capped at 
the Eddington limit, which inherently scales linearly with $M_{\rm BH}$ 
and thus perfectly neutralizes the mass dependence in $g$. At lower 
redshifts, these mass intervals dramatically decouple, diverging by up 
to 1.3 dex at $z<0.75$. We can therefore conclude that the global SMBH 
population in HR5 transitions out of the Eddington-limited regime below 
$z\simeq3$. Furthermore, the high-redshift ($z>3.5$) median rate of 
$4.9\times10^{-9}\,\mathrm{yr^{-1}}$ corresponds to exactly 25 percent 
of the theoretical maximum for continuous Eddington-limited accretion 
(assuming a standard radiative efficiency of $0.1$). This indicates that, 
on average, the rapidly growing SMBHs spend a substantial fraction of 
each temporal interval actively accreting below the Eddington cap.

\subsection{Accumulated Mass of Removed SMBHs}

The heuristic pair-finding algorithm detailed in 
Section~\ref{sec:receiver_association} attempts to link every numerically 
removed SMBH to a surviving primary. For a given surviving SMBH $k$ 
evaluated at redshift $z$, we aggregate all secondary SMBHs swallowed 
by $k$ prior to this epoch. We then compare the cumulative sum of these 
removed masses against the current mass of the primary $k$. We formulate 
this accumulated mass ratio as
\begin{equation}
f_{{\rm cap}}^{k}(z)=\frac{1}{M_{{\rm BH}}^k(z)}
\sum_{j\,\in\,{\cal C}_k(z)}m_{2}^j,
\label{eq:captured_mass_fraction}
\end{equation}
where the set ${\cal C}_k(z)$ contains strictly the removed SMBHs 
swallowed directly by $k$ prior to the epoch at redshift $z$, and 
$m_{2}^j$ denotes the final recorded mass of the removed SMBH $j$. 
Crucially, any tertiary objects absorbed by an intermediate primary, which 
is subsequently swallowed by $k$, are naturally accounted for through 
the updated final mass of that intermediate primary. Thus, this 
hierarchical accounting strictly prevents any mass from being 
double-counted in our analysis.

The ratio $f_{{\rm cap}}^k$ can be readily extracted from the catalogue. 
However, the recorded histories do not guarantee that SMBH $k$ actually 
captured every secondary object flagged as swallowed. The numerator does 
not reflect the exact mass increase of $k$ during a given event, as the 
calculation does not incorporate any prescription for orbital decay below 
the resolution scale. Consequently, this quantity merely compares the 
present SMBH mass against the cumulative mass of the removed SMBHs presumed 
to be merged with it, rather than measuring the exact mass fraction acquired 
through verified physical captures.

\begin{figure}
\centering
\includegraphics[width=\columnwidth]{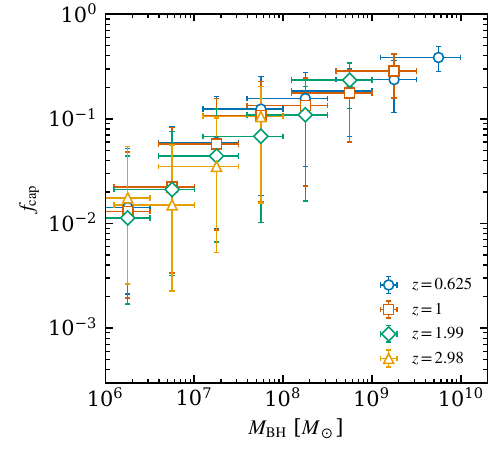}
\caption{Ratio of the accumulated mass from numerically removed SMBHs to 
the total mass of the heuristically assigned surviving SMBH, evaluated 
at four distinct redshifts. All mass values are sourced directly from 
the sink particle histories. Vertical bars indicate one standard deviation 
within each respective mass interval.}
\label{fig:merger_fraction}
\end{figure}

This ratio exhibits a strong dependence on the mass of the surviving SMBH. 
At $z=0.625$, the mean value shown in Figure~\ref{fig:merger_fraction} 
increases from 0.014 in the mass bin centered at $10^{6.25}\,M_{\odot}$ 
to 0.237 near $10^{9.25}\,M_{\odot}$. The large scatter at a fixed mass 
reflects the diverse binary capture histories among SMBHs that ultimately 
reach similar final masses.

In contrast, the dependence on redshift is relatively weak. For a given 
mass, the mean value varies by a maximum of 0.06 between $z=2.98$ and 
$z=0.625$, whereas the standard deviation among SMBHs within the same 
mass bin ranges from 0.03 to 0.13. Consequently, the dispersion within 
a single epoch exceeds the systematic shift between epochs by a factor 
of two or more across all mass bins. Ultimately, $f_{{\rm cap}}^k$ is 
primarily governed by the mass of the surviving SMBH and its individual 
capture history, with the measurement epoch playing only a marginal role.

We trace the capture history of the most massive SMBH (sink ID 11799) 
in the final HR5 output, which reaches a mass of $M_{\rm BH}=5.39\times10^{9}\,M_\odot$ 
at $z=0.625$. The entire capture hierarchy comprises 121 sink particles. 
While 28 removed SMBHs are directly flagged as swallowed by SMBH 11799, 
the inclusion of earlier hierarchical branches brings the total to 120 
presumed capture events across four levels. These events take place 
between $z=5.99$ and $z=0.631$, with 33 of them involving a mass ratio 
of $q \geq 0.1$.

\begin{figure*}
\centering
\includegraphics[width=\textwidth]{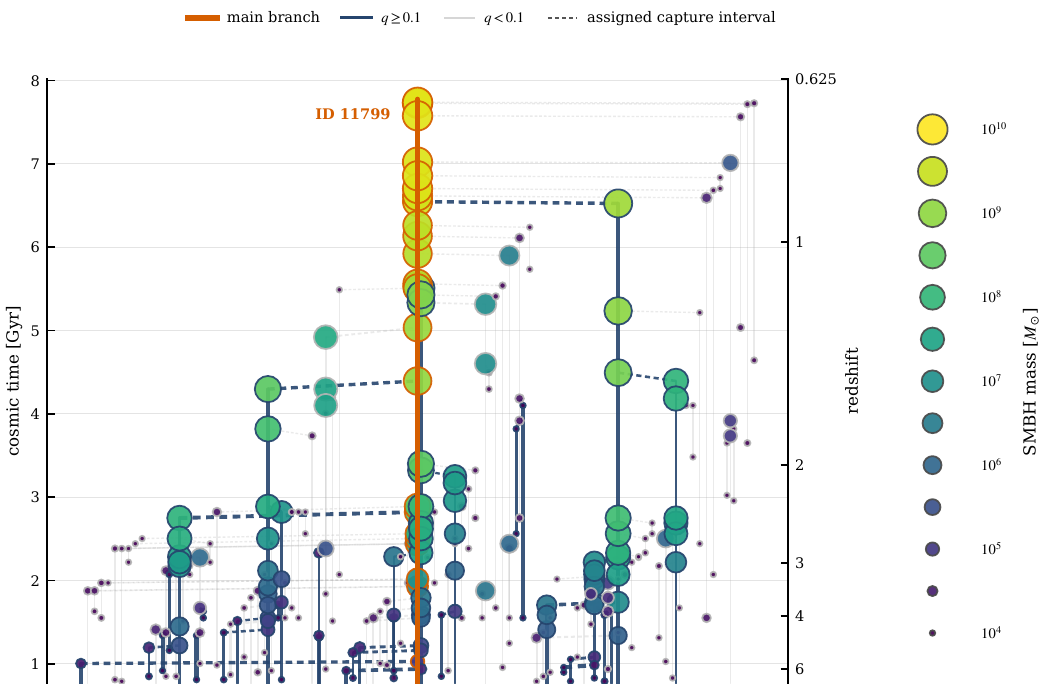}
\caption{Capture tree hierarchy tracking the numerical histories of the 
121 sink particles assigned to SMBH 11799, the most massive SMBH present 
in the final HR5 output. Solid lines map the fully resolved individual 
trajectories from $z=7$ down to $z=0.625$. The prominent orange line 
traces the primary SMBH 11799 itself. Dashed lines connect the final 
recorded output of each removed SMBH with its heuristically assigned 
surviving primary in the immediate subsequent output. Blue lines denote 
significant capture events with mass ratios $q\geq0.1$, whereas gray 
lines indicate minor events with smaller mass ratios. Circles pinpoint 
critical nodes: formation epochs post-$z=7$, the ultimate output prior 
to a possible capture, and the state of the surviving SMBH immediately 
following an assigned capture. The area of each circle scales linearly 
with $\log_{10}M_{\rm BH}$, while its interior color identically maps to 
this mass scale (reference bar at right, binned in 0.5 dex intervals). 
Note that horizontal positions merely serve to visually separate distinct 
branches and hold no spatial physical meaning.}
\label{fig:most_massive_capture_tree}
\end{figure*}

Figure~\ref{fig:most_massive_capture_tree} illustrates the resolved history 
of each sink particle within this hierarchy. Dashed curves connect the final 
recorded state of a removed SMBH to its presumed primary in the subsequent 
output, while the horizontal coordinate is arbitrary and used solely to 
visually separate the branches. Because the recorded histories cannot 
definitively identify the true partner for each removal, the figure reflects 
algorithmic catalogue assignments rather than a verified sequence of binary 
captures, and thus does not strictly establish physical coalescence.

\section{Active Supermassive Black Hole Pairs}\label{sec:dual_agn}

Two accreting SMBHs at kiloparsec separations may represent an early stage of
orbital decay before the pair reaches the unresolved nuclear region.
Observations select such pairs through projected separation, line-of-sight
velocity, luminosity in a specified band, and the morphology of the host
galaxies. The inferred abundance depends on the luminosity limit, spatial
resolution, obscuration, selection of host galaxies, and denominator used for
the pair fraction \citep{Liu2011,Koss2012,VanWassenhove2012,Capelo2017}. Even
under common selection criteria, cosmological simulations predict abundances
that differ by as much as two orders of magnitude
\citep{PuertoSanchez2025}.

\subsection{Selection and Cosmic Abundance}

We examine SMBH pairs in all 17 available catalogues from $z=13.613$ to
$z=0.625$. An SMBH is assumed to be active when its bolometric luminosity satisfies
$L_{\rm bol}\geq10^{43}\,\mathrm{erg\,s^{-1}}$. We first select pairs of active
SMBHs with a three-dimensional physical separation from $0.5$ to
$30\,\mathrm{pkpc}$. We call this population spatially selected active SMBH
pairs. A host-confirmed dual AGN additionally requires the two SMBHs to occupy
distinct galaxies. The single-AGN comparison sample contains one active
and one dormant SMBH in two distinct galaxies.

The mask-free spatial selection yields a total of 12,620 active pairs 
across the 17 catalogues. Because each entry represents a single pair 
at a specific output, the same two SMBHs can satisfy the selection 
criteria at multiple outputs. Consequently, these 12,620 entries correspond 
to 10,449 distinct SMBH pairs, of which 1,933 appear at two or three 
different outputs. Furthermore, systems hosting three or more active 
members contribute multiple pair combinations. To ensure consistency 
with observational constraints, the number densities in this section 
are calculated by counting pairs at the output of each respective 
catalogue, accurately reflecting the quantity an observation would 
measure at that redshift.

Every abundance quoted in this subsection is therefore a direct count at one output
divided by the unmasked volume of the same output. We apply neither an orbital
delay model nor a redshift extrapolation when calculating these densities. The
same SMBH pair can enter the instantaneous abundance at more than one output,
whereas the evolutionary analyses below state explicitly when they count a
system only once.

Direct PSB galaxy assignments can be made for both SMBHs in 12,614 of these 
pairs. Among the classifiable systems, 997 reside within a single PSB 
galaxy, whereas the vast majority (11,617 pairs) inhabit two distinct 
PSB galaxies. This distinction becomes particularly significant at 
lower redshifts. Specifically, the fraction of pairs occupying distinct galaxy
hosts is 0.927 at $z=3.394$ and 0.951 at $z=2.848$, but it notably 
decreases to 0.775 at $z=1.499$ and 0.545 at $z=0.625$.

None of the seven outputs between $z=13.613$ and $z=9.267$ contain any 
SMBHs above the luminosity limit. The first non-zero spatial sample emerges 
at $z=8.666$, containing 179 active SMBHs and two pairs. We describe the
sample in detail at $z=2.848$. This output lies away from the refinement
transitions and is used both for the comparison with other simulations below
and for several subsequent analyses. At this output 61,878 active SMBHs form 2,008 spatially selected pairs. Both
SMBHs have a direct PSB assignment in every pair. The vast majority (1,909
pairs) reside in distinct PSB galaxies. In the remaining 99 pairs, both SMBHs
are hosted within a single PSB galaxy, indicating that their progenitor hosts
have already merged into one galaxy; neither black hole is without a host.

At $z=2.848$, the number density of the 1,909 distinct-host pairs is
$(1.45\pm0.12)\times10^{-4}\,\mathrm{cMpc^{-3}}$. The measured density is
highest at $z=3.394$, where 5,102 distinct-host pairs give
$(3.85\pm0.27)\times10^{-4}\,\mathrm{cMpc^{-3}}$. That output, however, lies
next to the refinement transition at $z\simeq4$. Its departure from the
fitted evolution below reflects a systematic resolution effect, so we do not
adopt it as the reference value. The distinct-host density drops to
$(9.36\pm3.54)\times10^{-7}\,\mathrm{cMpc^{-3}}$ by $z=0.625$. Our HR5
measurement at $z=2.848$ falls well within the range of $10^{-7}$ to
$10^{-3}\,\mathrm{cMpc^{-3}}$ reported across nine different cosmological
simulations evaluated under a common luminosity threshold
\citep{PuertoSanchez2025}.

The quoted uncertainties are derived from spatial jackknife resampling across 
eight equal-length regions along the longest axis of the zoom-in region. 
During each iteration, one region is omitted, and the number counts are divided 
by the exact unmasked volume retained in the remaining regions. Although the 
applied mask introduces a 2 to 9 percent variation in volume among these 
regions, using the exact retained volume rather than an assumed equal share 
alters the median error by merely 3 percent. We adopted the subdivision along 
the long axis into eight regions because it yields larger error estimates 
compared to using the other axes or subdividing into sixteen regions, thus 
providing a more conservative uncertainty bound. Furthermore, the jackknife 
procedure recomputes each pair fraction within every sample, naturally 
preserving the covariance between the numerator and the denominator. Note 
that the tabulated errors represent spatial variance only. This spatial term 
dominates the Poisson noise at all outputs except the final one ($z=0.625$). 
At this lowest redshift, the small sample of 12 distinct-host pairs yields 
a Poisson error of $2.70\times10^{-7}\,\mathrm{cMpc^{-3}}$, which is 
comparable to the spatial error of $3.54\times10^{-7}\,\mathrm{cMpc^{-3}}$. 
Adding these two sources of error in quadrature would widen the total 
uncertainty at $z=0.625$ to $4.45\times10^{-7}\,\mathrm{cMpc^{-3}}$.

The measured densities rise toward $z\simeq3$ and decline on either side. We
describe the evolution of each population $X$ with the double power law that
\citet{MadauDickinson2014} introduced for the cosmic star formation rate
density,
\begin{equation}
 n_X(z)=n_{0,X}\frac{(1+z)^{\alpha_X}}
 {1+\left[(1+z)/(1+z_{{\rm c},X})\right]^{\beta_X}},
 \label{eq:madau_dickinson_density}
\end{equation}
where $X$ denotes active SMBHs, spatially selected active SMBH pairs, or
host-confirmed dual AGNs. The normalization $n_{0,X}$ has units of
$\mathrm{cMpc^{-3}}$, the exponent $\alpha_X$ sets the power-law decline toward
low redshift, $z_{{\rm c},X}$ sets the turnover, and $\beta_X$ steepens the
high-redshift fall. The same form is standard for the evolution of an abundance
with cosmic time, and it approaches a power law on both sides of the turnover
rather than the Gaussian cutoff which the measurements reject at low redshift.
The fitted function summarizes the measured outputs only. We do not extend
the function below the final HR5 output at $z=0.625$ to infer an unobserved
dual-AGN population.

\begin{figure*}
\centering
\includegraphics[width=\textwidth]{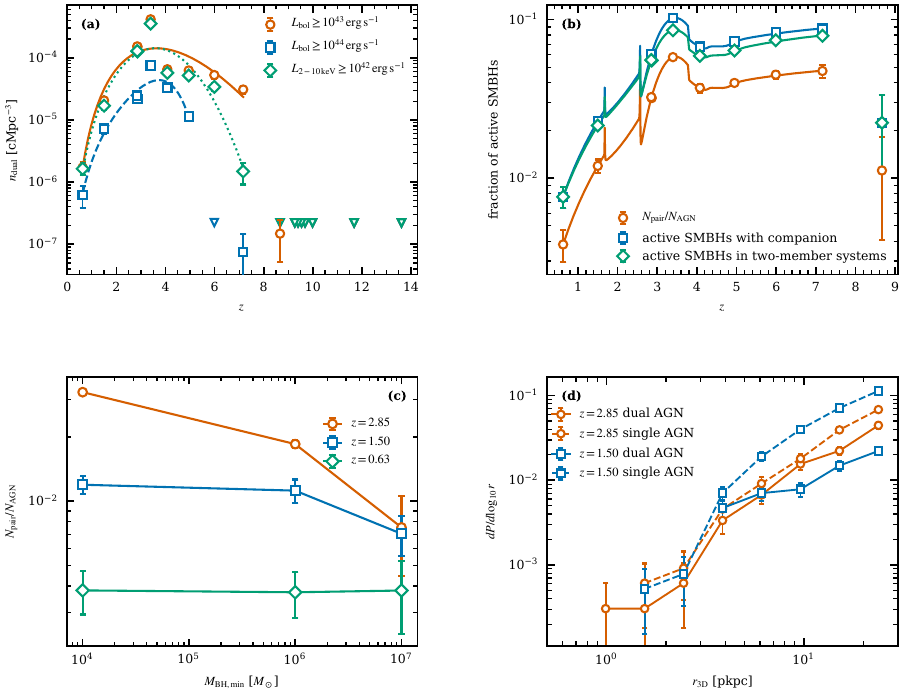}
\caption{Abundance of spatially selected active SMBH pairs and single-AGN pairs
in HR5. Panel (a) shows the number density of active SMBH pairs in all 17 available
outputs for two bolometric limits and one hard-X-ray limit. Inverted triangles
mark 95 percent Poisson upper limits for outputs with no candidate pair. The
curves show the double power law of
Equation~\ref{eq:madau_dickinson_density} fitted to each number density and
remain within the measured redshift interval. Panel (b) compares
$N_{\rm pair}/N_{\rm AGN}$ with the fraction of active SMBHs in all pairs and
with the fraction in systems that contain exactly two members. Curves in panel
(b) are locally weighted quadratic interpolations in $\log(1+z)$. Panel (c)
shows how $N_{\rm pair}/N_{\rm AGN}$ varies with the minimum SMBH mass. Panel
(d) compares the three-dimensional separations of the dual AGN candidates and
the single-AGN pairs with $M_{\rm BH}\geq10^{6}\,M_\odot$. Panels (a) and (c)
show uncertainties from spatial jackknife estimates across eight regions.
Panel (b) shows the same jackknife uncertainties for
$N_{\rm pair}/N_{\rm AGN}$ and count uncertainties for the other two
fractions.}
\label{fig:dual_demographics}
\end{figure*}

We fit $\ln n_X$ against the jackknife errors of Table~\ref{tab:active_pair_abundance}
for every output that contains at least three pairs. HR5 raises its maximum
refinement level at fixed expansion factors. The outputs adjacent to the
transitions at $z\simeq9$ and $z\simeq4$ have a resolution systematic which the
jackknife error does not describe. The three affected outputs at $z=8.666$,
$z=4.074$, and $z=3.394$ depart from the fitted curve by $-3.3$, $-0.5$, and
$+0.6$ to $+1.1$ in $\ln n$ with the same sign in every population. We therefore
exclude these outputs from the fit and mark them separately in
Figure~\ref{fig:dual_demographics}. The mask leaves two pairs at $z=8.666$ in
the spatially selected and distinct-host samples. That output therefore also
fails the requirement of three pairs in those two rows. Every fit uses the same
seven outputs from $z=0.625$ to $z=7.166$. We then add a fitted fractional
systematic floor $s$ in quadrature to the jackknife errors. When we retain the three outputs with a broadened error instead of excluding them, every parameter moves by less than $0.3\sigma$. When we drop the near-duplicate epoch at $z=2.859$, the peak redshift moves by less than 0.03. Seven epochs constrain four shape
parameters together with the floor $s$, which is five fitted quantities in all.
We therefore quote the peak redshift with the central 68 percent range of 400
resamplings of the fitted outputs rather than with the formal error. When we omit one output at a time, the peak redshift moves over a comparable range from $z=2.09$ to 3.20 for the dual AGNs in distinct PSB galaxies. The reduced chi-square quoted in
Table~\ref{tab:density_fit} uses the jackknife errors alone and therefore
measures the scatter which the floor absorbs. That value falls between 1.1 and
3.2. Table~\ref{tab:density_fit} gives the parameters. The mask changes the
normalization while leaving the shape parameters equal within their
uncertainties.

As published in literature, dual fractions use several definitions for the numerator. When every
pair enters the numerator once, $N_{\rm pair}/N_{\rm AGN}$ reaches 0.0325 at
$z=2.848$. At the same redshift, the fraction of active SMBHs with at least one
active companion reaches 0.0608. A numerator restricted to active SMBHs in systems with exactly two active members lowers the fraction to 0.0556 because
321 active SMBHs belong to systems with at least three members. The ratio
$N_{\rm pair}/N_{\rm AGN}$ decreases to 0.0119 at $z=1.499$ and 0.0038 at
$z=0.625$. Figure~\ref{fig:dual_demographics} shows that the definition of the
numerator changes the measured abundance by nearly a factor of two.

The luminosity and mass limits also change the selected population. A bolometric limit of $10^{44}\,\mathrm{erg\,s^{-1}}$ lowers $N_{\rm pair}/N_{\rm AGN}$ to 0.0187, 0.0094, and 0.0045 at the three
redshifts. A hard-X-ray selection with
$L_{2-10\,{\rm keV}}\geq10^{42}\,\mathrm{erg\,s^{-1}}$ gives 0.0302, 0.0112,
and 0.0042. Here, we calculate the hard-X-ray luminosity with the luminosity-dependent
bolometric correction adopted in the HR5 AGN catalogue as,
\begin{equation}
 \frac{L_{\rm bol}}{L_{2-10\,{\rm keV}}}
 =4.073\,\ell^{-0.026}+12.60\,\ell^{0.078},
 \label{eq:bolometric_correction}
\end{equation}
where $\ell\equiv L_{\rm bol}/(10^{10}L_\odot)$ \citep{Marconi2004}. A lower limit on SMBH mass has a stronger effect at high redshift.
At $z=2.848$, the ratio decreases from 0.0325 for the seed-inclusive sample to
0.0185 for $M_{\rm BH}\geq10^{6}\,M_\odot$ and 0.0075 for
$M_{\rm BH}\geq10^{7}\,M_\odot$.

The HR5 separation interval of $0.5\leq r_{\rm 3D}/\mathrm{pkpc}<30$ matches the
three-dimensional separation interval adopted for ASTRID. Both studies also
require $L_{\rm bol}\geq10^{43}\,\mathrm{erg\,s^{-1}}$ for their simulated AGNs. ASTRID
additionally requires $M_{\rm BH}>10^{7}\,M_\odot$ for each member AGN
\citep{Chen2023}. The same mass limit applied to HR5 gives the ratio 0.0075 quoted above. The full HR5 sample includes SMBH seeds and does not support a
direct comparison with ASTRID.

\begin{figure*}
\centering
\includegraphics[width=\textwidth]{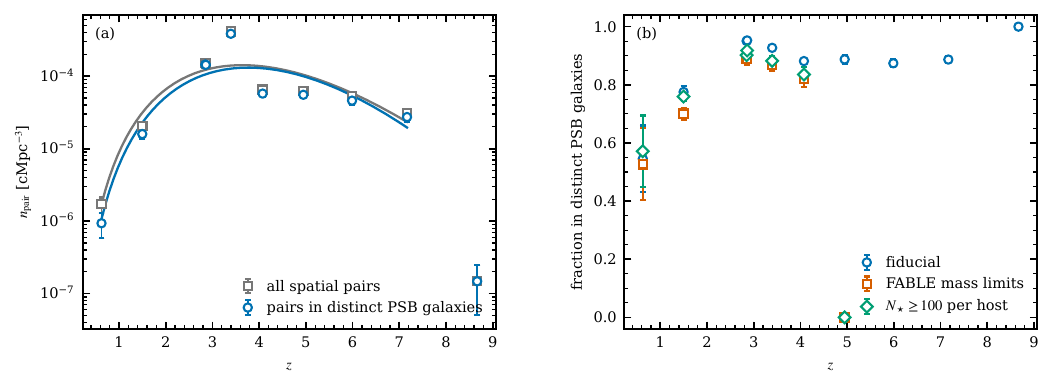}
\caption{Host-galaxy demographics of active SMBH pairs in HR5. Panel (a)
compares all pairs selected by luminosity and three-dimensional separation
with the subset in two distinct PSB galaxies. Curves show the fitted double
power law within the measured interval. Panel (b) gives the fraction
of classifiable pairs in distinct PSB galaxies for the fiducial selection, the
FABLE mass analogue, and the requirement of at least 100 stellar particles in
each host. Vertical intervals show spatial jackknife uncertainties from eight
regions.}
\label{fig:host_demographics}
\end{figure*}

The comparison by \citet{PuertoSanchez2025} also adopts an outer separation of
$30\,\mathrm{pkpc}$ and the same bolometric threshold. Its dual AGNs are supposed to reside in
different galaxies because only the most massive SMBH in each galaxy enters the
sample. The comparison also imposes lower limits on stellar mass which begin at
$10^{9}\,M_\odot$. HR5 is able to identify different PSB galaxies directly. The host
mass in HR5, however, includes all stellar particles assigned to a PSB galaxy
and does not reproduce the aperture used in every comparison simulation.
Figure~\ref{fig:host_demographics} therefore shows the effect of the host
definition and two mass-resolution selections without treating them as
identical observational samples.

\begin{table*}
\centering
\caption{Redshift evolution of active SMBH pairs selected by
three-dimensional separation. The table includes pairs in one PSB galaxy and
pairs in two distinct PSB galaxies. The last two columns give the count
$N_{\rm dist}$ and number density $n_{\rm dist}$ of the pairs in two distinct
PSB galaxies alone. Uncertainties come from spatial jackknife
estimates across eight regions. Outputs with no active SMBH above the
luminosity limit are omitted. The second column gives the effective
comoving volume which the zoom-boundary mask retains at each output. The
retained volume normalizes the two densities in the same row.}
\label{tab:active_pair_abundance}
\footnotesize
\setlength{\tabcolsep}{2.8pt}
\begin{tabular}{rrrrrrrrr}
\hline
$z$ & $V_{\rm eff}\,[10^{7}\mathrm{cMpc^{3}}]$ & $N_{\rm AGN}$ & $n_{\rm AGN}\,[\mathrm{cMpc^{-3}}]$ & $N_{\rm pair}$ &
$n_{\rm pair}\,[\mathrm{cMpc^{-3}}]$ & $N_{\rm pair}/N_{\rm AGN}$ & $N_{\rm dist}$ & $n_{\rm dist}\,[\mathrm{cMpc^{-3}}]$ \\
\hline
8.666 & 1.350 & 179 & $(1.326\pm0.119)\times10^{-5}$ & 2 & $(1.481\pm0.970)\times10^{-7}$ & $0.01117\pm0.00712$ & 2 & $(1.481\pm0.970)\times10^{-7}$ \\
7.166 & 1.347 & 8,747 & $(6.496\pm0.534)\times10^{-4}$ & 415 & $(3.082\pm0.448)\times10^{-5}$ & $0.04744\pm0.00435$ & 368 & $(2.733\pm0.390)\times10^{-5}$ \\
5.989 & 1.342 & 15,722 & $(1.171\pm0.094)\times10^{-3}$ & 707 & $(5.266\pm0.650)\times10^{-5}$ & $0.04497\pm0.00259$ & 618 & $(4.603\pm0.594)\times10^{-5}$ \\
4.946 & 1.337 & 20,934 & $(1.565\pm0.124)\times10^{-3}$ & 835 & $(6.243\pm0.640)\times10^{-5}$ & $0.03989\pm0.00173$ & 741 & $(5.540\pm0.603)\times10^{-5}$ \\
4.074 & 1.332 & 23,419 & $(1.759\pm0.135)\times10^{-3}$ & 869 & $(6.525\pm0.711)\times10^{-5}$ & $0.03711\pm0.00241$ & 766 & $(5.752\pm0.646)\times10^{-5}$ \\
3.394 & 1.326 & 94,913 & $(7.158\pm0.527)\times10^{-3}$ & 5,507 & $(4.153\pm0.286)\times10^{-4}$ & $0.05802\pm0.00129$ & 5,102 & $(3.848\pm0.267)\times10^{-4}$ \\
2.859 & 1.321 & 62,124 & $(4.704\pm0.309)\times10^{-3}$ & 1,988 & $(1.505\pm0.121)\times10^{-4}$ & $0.03200\pm0.00095$ & 1,892 & $(1.433\pm0.117)\times10^{-4}$ \\
2.848 & 1.320 & 61,878 & $(4.686\pm0.304)\times10^{-3}$ & 2,008 & $(1.521\pm0.127)\times10^{-4}$ & $0.03245\pm0.00106$ & 1,909 & $(1.446\pm0.124)\times10^{-4}$ \\
1.499 & 1.301 & 22,363 & $(1.719\pm0.107)\times10^{-3}$ & 267 & $(2.053\pm0.276)\times10^{-5}$ & $0.01194\pm0.00117$ & 207 & $(1.592\pm0.216)\times10^{-5}$ \\
0.625 & 1.282 & 5,770 & $(4.500\pm0.174)\times10^{-4}$ & 22 & $(1.716\pm0.404)\times10^{-6}$ & $0.00381\pm0.00087$ & 12 & $(9.359\pm3.537)\times10^{-7}$ \\
\hline
\end{tabular}
\end{table*}

\begin{table*}
\centering
\caption{Parameters of the double power law of
Equation~\ref{eq:madau_dickinson_density} fitted to the number densities of
active SMBHs, spatially selected active SMBH pairs, and dual AGNs in distinct
PSB galaxies. The selection requires
$L_{\rm bol}\geq10^{43}\,\mathrm{erg\,s^{-1}}$. We fit $\ln n_X$ against the
jackknife errors with a fitted fractional systematic floor $s$ added in
quadrature, using seven outputs from $z=0.625$ to $z=7.166$. The outputs
adjacent to the maximum-refinement-level transitions at $z=8.666$, $z=4.074$,
and $z=3.394$ are excluded from the fit. The reduced chi-square uses the
jackknife errors alone. The peak redshift and peak density follow from the
fitted parameters. The parameters are strongly correlated, with a correlation
coefficient near $-0.9$ between $\alpha$ and $z_{\rm c}$ in every row. The
tabulated uncertainties should not be propagated as independent quantities. The
peak redshift is the stable combination. Its interval encloses the central 68
percent of 400 resamplings of the fitted outputs, which is wider than the
formal error and reflects the small number of independent outputs. Rows labelled
masked apply the zoom-boundary mask. Active pairs are the spatially selected active
SMBH pairs and dual AGNs are the pairs in distinct PSB galaxies.}
\label{tab:density_fit}
\footnotesize
\setlength{\tabcolsep}{4pt}
\begin{tabular}{llrrrrrrr}
\hline
Population & Sample & $n_0\,[\mathrm{cMpc^{-3}}]$ & $\alpha$ & $z_{\rm c}$ &
$\beta$ & $s$ & $\chi^2/\mathrm{dof}$ & $z_{\rm peak}$ \\
\hline
Active SMBHs & unmasked & $(1.41\pm0.37)\times10^{-4}$ & $3.38\pm0.38$ & $2.87\pm0.30$ & $6.93\pm0.32$ & 0.106 & 3.17 & $2.84^{+0.24}_{-0.52}$ \\
Active SMBHs & masked & $(7.97\pm2.08)\times10^{-5}$ & $3.50\pm0.37$ & $2.85\pm0.29$ & $7.02\pm0.31$ & 0.104 & 3.03 & $2.85^{+0.22}_{-0.56}$ \\
Active pairs & unmasked & $(2.04\pm0.84)\times10^{-7}$ & $5.73\pm0.52$ & $2.82\pm0.27$ & $8.72\pm0.38$ & 0.114 & 2.17 & $3.11^{+0.21}_{-0.71}$ \\
Active pairs & masked & $(7.11\pm3.52)\times10^{-8}$ & $6.32\pm0.59$ & $2.70\pm0.23$ & $9.13\pm0.39$ & 0.071 & 1.38 & $3.05^{+0.24}_{-0.60}$ \\
Dual AGNs & masked & $(2.11\pm1.51)\times10^{-8}$ & $7.33\pm0.81$ & $2.61\pm0.21$ & $10.10\pm0.55$ & 0.034 & 1.08 & $2.97^{+0.23}_{-0.88}$ \\
\hline
\end{tabular}
\end{table*}

Figure~\ref{fig:host_demographics} divides the spatial sample according to
the directly identified PSB galaxies. The distinction changes the abundance
only modestly near its maximum. The change becomes substantial by $z=0.625$, when
about half of the classifiable close active pairs already reside in one PSB
galaxy. The result remains similar under the FABLE mass analogue or a
requirement of 100 directly counted stellar particles in each host.

\subsection{Projection, Nuclear Activity, and Obscuration}

Every dual AGN candidate has a three-dimensional separation and relative
velocity. We project both vectors along 128 nearly uniform viewing directions
and add the Hubble velocity across the line-of-sight separation.
Two AGNs are classified as a projected pair when they satisfy 
$0.5\leq r_{\rm p}/\mathrm{pkpc}\leq30$, where $r_{\rm p}$ is the projected distance between them. At $z=2.848$, limits on line-of-sight
velocity of 300 and $600\,\mathrm{km\,s^{-1}}$ retain 88.8 and 99.0 percent of
the three-dimensional pairs after averaging over direction. The retained fractions are
86.9 and 98.2 percent at $z=1.499$ (Figure~\ref{fig:dual_precursors}(a)).
The calculation gives the fraction of known three-dimensional pairs that pass
the projected selection. The projection effect of unrelated AGNs is not considered here.

The ranges of observational constraints differ from the HR5 selection. The SDSS
sample of \citet{Liu2011} uses
\begin{equation}
5\leq \frac{ r_{\rm p} } { h_{70}^{-1}\,\mathrm{kpc}}<100,
\end{equation}
with $|\Delta v|<600\,\mathrm{km\,s^{-1}}$. The COSMOS-Web search instead uses
$r_{\rm p}<15\,\mathrm{kpc}$ \citep{Li2025}. Expressed as proper distances in
the cosmology adopted here, the three selections read $5.1$ to
$102\,\mathrm{pkpc}$ for \citet{Liu2011}, below $15\,\mathrm{pkpc}$ for
\citet{Li2025}, and $0.5$ to $30\,\mathrm{pkpc}$ for the projected HR5 pairs.
The HR5 population uses
the true three-dimensional distance and matches neither observational interval.
The projection calculation measures only the fraction of known HR5 pairs that
satisfy the stated limits over different viewing directions.

The comparison between dual AGN candidates and single-AGN pairs (one is active but the other one is dormant) imposes
$M_{\rm BH}\geq10^{6}\,M_\odot$ on both members because inactive seed-mass
companions otherwise dominate the single-AGN sample. At $z=2.848$, the selection
gives 307 dual AGN candidates and 462 single-AGN pairs. The median SMBH mass
ratios of the two samples are $0.380^{+0.031}_{-0.032}$ and
$0.321^{+0.027}_{-0.017}$, where the intervals are the central 68 percent of
4000 bootstrap resamples of the median. A two-sided Mann--Whitney test gives
$p=0.012$. At $z=1.499$, the 217 dual AGN candidates have a median mass ratio
of $0.462^{+0.038}_{-0.033}$ while the 966 single-AGN pairs have a lower median
ratio of $0.300^{+0.017}_{-0.021}$ (Figure~\ref{fig:dual_precursors}(b)),
and the same test gives
$p=6\times10^{-9}$. The shift is therefore marginal at the higher redshift and
firm at the lower one. It agrees with the tendency in ASTRID
for simultaneous activity to occur more often in pairs with comparable SMBH
masses \citep{Chen2023}.

Now we consider the effect of neutral-hydrogen attenuating the AGN luminsotiy and, as a result, changing the statistics of dual AGNs.
We model the hydrogen column density along the six Cartesian directions at
$z=2.848$ and $z=0.625$. Each ray starts at the SMBH and accumulates the
hydrogen of the gas cells belonging to the same self-bound structure. The
integral therefore terminates at the boundary of the host rather than at the
edge of the box. A cell counts as neutral when its hydrogen number density exceeds
$0.1\,\mathrm{cm^{-3}}$, which is the star formation threshold of HR5, and as
fully ionised below it. For the mass-limited population at $z=2.848$,
91.3 percent of the sightlines toward active members of dual AGN candidates
have $N_{\rm H}\geq10^{23}\,\mathrm{cm^{-2}}$. The corresponding fraction for
single-AGN pairs reaches 89.7 percent. At
$N_{\rm H}\geq10^{24}\,\mathrm{cm^{-2}}$, the fractions reach 35.4 and
38.8 percent. A dual AGN candidate contributes twelve sightlines and a
single-AGN pair six, because only the active members are sampled. Many of the
sampled sightlines therefore pass through substantial
columns of dense gas. The six directions sample the sky far more coarsely
than the 128 directions used for the projection statistics. The two
calculations are therefore not directly comparable. The column densities do not, however, determine
an observed dual fraction because attenuation also depends on the intrinsic
spectrum, redshift, and detector response.

\begin{figure}
\centering
\includegraphics[width=\columnwidth]{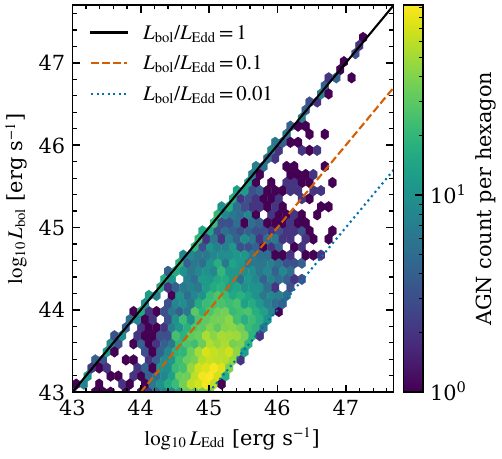}
\caption{Bolometric luminosity compared with the Eddington luminosity for 5,770
AGNs in HR5 at $z=0.625$. The color code of the hexagonal cells indicates the number of AGNs. Diagonal
lines mark Eddington ratios of 1, 0.1, and 0.01. Every AGN in the sample
satisfies $L_{\rm bol}\geq10^{43}\,\mathrm{erg\,s^{-1}}$.}
\label{fig:eddington_luminosity}
\end{figure}

At $z=0.625$, HR5 contains 5,770 SMBHs with
$L_{\rm bol}\geq10^{43}\,\mathrm{erg\,s^{-1}}$ inside the zoom-boundary mask. For every active SMBH, we
calculate $L_{\rm Edd}=1.26\times10^{38}(M_{\rm BH}/M_\odot)\,\mathrm{erg\,s^{-1}}$. Figure~\ref{fig:eddington_luminosity} compares the
bolometric luminosity with the Eddington luminosity. The Eddington ratios have a median of 0.0406 and a central 68 percent interval from 0.0158 to 0.254. Of these AGNs, 28.3 percent have $L_{\rm bol}/L_{\rm Edd}\geq0.1$ while the largest ratio remains below unity.

\begin{figure*}
\centering
\includegraphics[width=\textwidth]{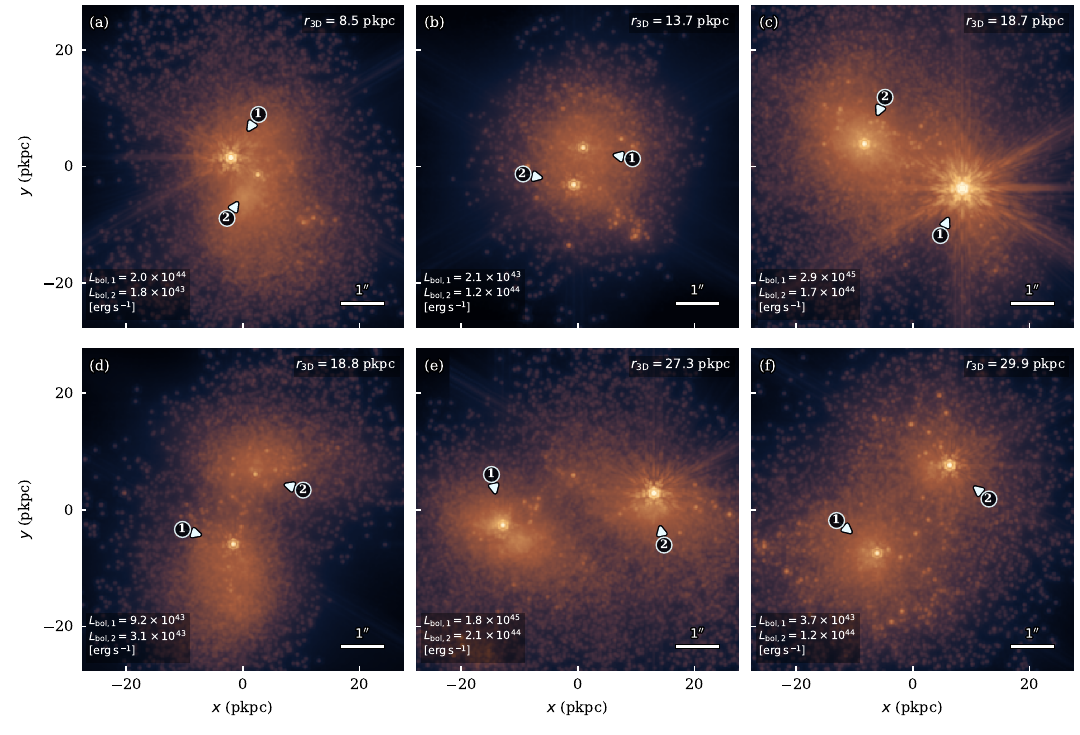}
\caption{Mock JWST/NIRCam F200W images of six HR5 dual AGN candidates at
$z=0.625$. \texttt{SKIRT 9} propagates radiation from stellar particles and two
active nuclei through the three-dimensional distribution of dust. Both nuclei
have observer-aligned biconical emission with a half-opening angle of 30
degrees. Labels at lower
left give the two bolometric luminosities in $\mathrm{erg\,s^{-1}}$. Numbers at
the arrow tails identify the corresponding luminosities. Labels at upper right
give the three-dimensional separation. Each panel includes a
$1\,\mathrm{arcsec}$ scale bar corresponding to $6.97\,\mathrm{pkpc}$ in
the HR5 cosmology at $z=0.625$. Panels (d) and (f) fall in the zoom-boundary-masked
region and lie outside the mask-free samples used elsewhere in this paper;
we retain them here only as morphological illustrations.}
\label{fig:jwst_dual_agn_mock}
\end{figure*}

Figure~\ref{fig:jwst_dual_agn_mock} shows a mock near-infrared view of six dual AGN candidates at $z=0.625$. The six systems come from an SMBH catalogue cross-matched with the galaxy catalogue. Each pair lies in two galaxies within one halo and contains exactly two SMBHs. Every host contains at least 100 star particles. We select the six systems at approximately equal quantiles of three-dimensional separation without imposing a criterion on image morphology. The selected separations span $8.49\leq r_{\rm 3D}/\mathrm{pkpc}\leq29.95$.

We use \texttt{SKIRT 9} \citep{Camps2020} to generate the mock observations of dual AGN candidates and their host galaxies.
\texttt{SKIRT 9} propagates radiation through the three-dimensional distributions of stellar particles and AMR cells that contain dust. The spectral energy distribution of each star
particle is modeled using an FSPS spectrum for a simple stellar population with the
appropriate age, initial mass, and metallicity \citep{Conroy2009}, for the
initial mass function of \citet{Kroupa2001}. Each active SMBH is represented by
the quasar template of \citet{Schartmann2005} as implemented by
\citet{Stalevski2012}, normalised to its HR5 bolometric luminosity, and emits
into an observer-aligned bicone of half-opening angle 30 degrees. Conservation
of the bolometric luminosity then raises the on-axis specific intensity by a
factor of 7.464 relative to isotropic emission. Each system receives
$10^{7}$ photon packets. We assign dust to gas cells with $T/\mu\leq10^6\,\mathrm{K}$, assuming a dust-to-metal ratio of 0.4. The optical properties are computed with the Milky-Way mixture model of \citet{Weingartner2001}. The radiative transfer includes
absorption and multiple scattering but excludes thermal emission from dust.

The dust prescription is generous, because a dust-to-metal ratio of 0.4 is
applied to every cell below $10^{6}\,\mathrm{K}$ per mean molecular weight
rather than to a star-forming or dense subset. Comparing the unattenuated and
attenuated images measures what that choice costs. The F200W attenuation runs
from 0.17 to 1.66 magnitudes across the six systems with a median of 0.54, and
the spread follows the gas content of the host. Scattered light supplies 11 to
16 percent of the emergent flux. The mock therefore overstates extinction by an
amount that stays below one magnitude for five of the six systems.
The images also fix where the observational difficulty lies. At $z=0.625$ the
F200W point spread function subtends $0.42\,\mathrm{pkpc}$ while the six
separations span 8.49 to $29.95\,\mathrm{pkpc}$. Angular resolution therefore
does not limit a JWST search of this population. Nuclear contrast against the
host and obscuration do. These six images do not predict a survey yield. They
show selected systems in one simulation output rather than a light cone and do
not model a survey footprint, source completeness, or cosmic variance. A
prediction for the number of resolved dual AGNs requires those additional
steps.
Each AGN has a quasar spectrum normalized to the bolometric luminosity recorded in HR5. The biconical emission from both nuclei points along the line of sight
with a half-opening angle of 30 degrees. Conservation of bolometric luminosity raises the intensity along the cone axis by a factor of 7.46 relative to isotropic emission. The adopted orientation represents a view along the
emission cones and does not predict the distribution over random inclinations.

We use $10^7$ photon packets to model each system, integrate the emergent light over
the observer-frame NIRCam F200W response, and convolve the image with the point-spread function for F200W sampled at the detector pixel scale. All six panels use the same
base-10 logarithmic scale. Before the logarithmic display, the peaks at the AGN positions in the linear surface-brightness maps exceed the brightest pixels outside the nuclear apertures by factors from 3.52 to 117.

\subsection{Evolution of Host Galaxies after Dual Activity}\label{sec:host_evolution}

We next test whether simultaneous SMBH activity is associated with a faster merger of the two host galaxies. In this analysis, we impose restrictions that both SMBHs must satisfy
$M_{\rm BH}\geq10^{6}\,M_\odot$, and the pair must reside in two different PSB
galaxies at the selected output. We apply the FABLE mass analogue described in
Section~\ref{sec:host_links} before matching the samples.

To construct a robust comparative framework at any given redshift, we 
employ propensity score matching to carefully pair the dual-AGN and 
single-AGN samples. The propensity score is formulated using a 
comprehensive suite of covariates such as the primary SMBH mass, the SMBH 
mass ratio, their spatial separation and relative speed, alongside 
the stellar masses and gas-to-stellar mass ratios of both host galaxies. 
To rigorously filter out inadequate pairs, we impose a strict caliper 
width of 0.2 standard deviations in the propensity logit. Furthermore, 
we validate the integrity of our matched samples by retaining an output 
only if the absolute standardized mean difference drops below 0.2 for 
every measured quantity. Finally, to prevent temporal redundancy, 
closely spaced outputs separated by intervals shorter than 
$0.05\,\mathrm{Gyr}$ are systematically excluded to avoid double counting.

\begin{figure*}
\centering
\includegraphics[width=\textwidth]{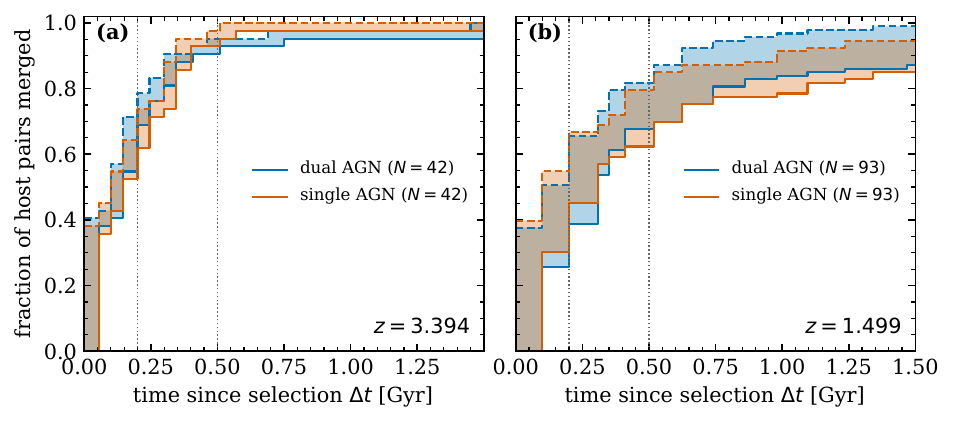}
\caption{Time to the host-galaxy merger for the matched dual-AGN and
single-AGN systems in the FABLE mass analogue at (a) $z=3.394$ and (b)
$z=1.499$. Each band shows the cumulative fraction of systems whose two PSB
galaxies have merged by the time $\Delta t$ after selection. The solid lower
edge counts mergers that certainly occur by $\Delta t$ and the dashed upper
edge also counts mergers that may occur by $\Delta t$ given the spacing
between saved galaxy catalogues. The upper edge also includes the few systems
whose descendant is ambiguous or whose track ends. Dotted vertical lines mark
the windows of 0.2 and $0.5\,\mathrm{Gyr}$.}
\label{fig:matched_hosts}
\end{figure*}

The final mask-free sample comprises 135 matched pairs of systems across 
two redshifts, with each pair consisting of one dual-AGN and one single-AGN 
system. Notably, the output at $z=2.848$ yields no matched sample as its 
smaller mask-free population fails to satisfy the stringent limits on 
post-match covariate imbalance. By tracking both PSB galaxies, we determine
whether they merge within a $0.5\,\mathrm{Gyr}$ window. The window balances
two requirements. It is long enough to span about five intervals between
saved galaxy catalogues at $z=1.499$ and about ten at $z=3.394$, so that the bounds on
each merger fraction are narrow enough for a statistical comparison rather
than being set by the discreteness of the catalogues. It is also short enough to lie well within
the $3.5\,\mathrm{Gyr}$ that separate $z=1.499$ from the final output.
Figure~\ref{fig:matched_hosts} shows the full distribution of the time to the
host-galaxy merger, allowing the samples to be compared at other time
windows. Because of the
discrete temporal spacing between saved galaxy outputs, we derive lower 
and upper bounds for the merger fractions in each sample. As detailed in 
Table~\ref{tab:matched_hosts} and Figure~\ref{fig:matched_hosts}, the 
bounds on the fractional difference ($\Delta f$) between the dual-AGN 
and single-AGN systems consistently encompass zero at every redshift. 
The central 68 percent confidence intervals, derived from 2,000 bootstrap 
resamplings, reinforce this conclusion. Ultimately, within the measured 
properties and time intervals, the HR5 simulation yields no statistical 
evidence that simultaneous AGN activity significantly alters the probability 
of two close host galaxies merging within $0.5\,\mathrm{Gyr}$.

Furthermore, these matched samples establish the minimum detectable 
difference for our analysis. Given the 42 and 93 matched systems at their 
respective measured fractions, an absolute difference in $\Delta f$ of 
approximately 0.16 and 0.18 would be requisite for a statistically 
significant detection at standard confidence thresholds. The empirical 
bounds which we measure are narrower than this requirement solely at $z=3.394$. 
While consistent with a null difference at both redshifts, the measured 
bounds still permit a discrepancy approaching 0.2 at $z=1.499$. 
Consequently, this comparative analysis places only weak statistical
constraints on the merger rates of the two host galaxies.

At $z=3.394$, host galaxies merge within $0.5\,\mathrm{Gyr}$ in
90 to 95 percent of the systems in both samples, leaving little room for a
difference over this window. A shorter window does not resolve a difference. Within $0.2\,\mathrm{Gyr}$ the fractions
are 0.690--0.786 for the dual AGNs and 0.619--0.738 for the single AGNs at
$z=3.394$, so that $\Delta f$ lies between $-0.048$ and 0.167. At $z=1.499$
the fractions are 0.387--0.656 and 0.452--0.667, and $\Delta f$ lies between
$-0.280$ and 0.204. The bounds on $\Delta f$ include zero at every window from
0.1 to $1\,\mathrm{Gyr}$ at both redshifts. At $z=1.499$ the bounds widen at
short windows because the galaxy catalogues are spaced by about
$0.1\,\mathrm{Gyr}$, comparable with the window itself.

To rigorously assess the robustness of the matching procedure itself, 
we perform two additional tests. First, upon tightening the caliper width 
from 0.2 to 0.1 standard deviations in the propensity logit, the matched 
sample decreases slightly from 135 to 124 systems. Under these stricter 
criteria, the bounds on $\Delta f$ range from $-0.118$ to $0.000$ at 
$z=3.394$, and from $-0.122$ to $0.189$ at $z=1.499$. Crucially, both 
intervals continue to include zero, affirming the stability of our initial 
findings.

Second, we address the uncertainty inherent in the matching process. 
The bootstrap analysis presented in Table~\ref{tab:matched_hosts} 
resamples only the finalized matched pairs, thereby propagating solely 
the outcome noise. To capture the full variance, we repeat the entire 
matching pipeline within every bootstrap iteration. Specifically, each 
resample draws a candidate pair population with replacement, dynamically 
re-estimates the propensity scores, performs a new matching of dual and 
single hosts, and subsequently re-traces their evolutionary descendants. 
Out of 200 comprehensive resamples, 137 retain a sufficient number of 
matched systems to yield a valid $\Delta f$. The resulting 95 percent 
confidence intervals span from $-0.023$ to $0.210$ at $z=1.499$, from 
$-0.046$ to $0.122$ at $z=2.848$, and from $-0.117$ to $0.056$ at 
$z=3.394$, with every interval consistently encompassing zero. Because 
these dynamic intervals are approximately twice as wide as the 
fixed-match bounds, we conclude that the assignment of matched partners 
introduces as much uncertainty as the eventual outcomes of the matched 
systems themselves. Finally, the number of usable resamples drops 
significantly from 115 at $z=1.499$ to a mere 22 at $z=3.394$, rendering 
the confidence interval at the highest redshift the least constrained 
of the three.

\begin{table*}
\centering
\caption{Host-galaxy evolution of matched dual-AGN and single-AGN systems in
the FABLE mass analogue. Fractions give lower and upper limits on the
probability that the two PSB galaxies merge within $0.5\,\mathrm{Gyr}$. Limits on $\Delta f=f_{\rm dual}-f_{\rm single}$ follow
from the spacing between saved galaxy outputs. Bootstrap ranges enclose the
outer central 68 percent limits from 2,000 resamplings. The samples are
restricted to the zoom-boundary mask. The output at $z=2.848$ yields no matched
sample under the limit on post-match covariate imbalance.}
\label{tab:matched_hosts}
\begin{tabular}{rrrrrr}
\hline
$z$ & $N_{\rm match}$ & $f_{\rm dual}$ & $f_{\rm single}$ & $\Delta f$ &
Bootstrap range \\
\hline
3.394 & 42 & 0.905--0.952 & 0.929--0.976 & $-0.071$--0.024 & $-0.119$--0.071 \\
1.499 & 93 & 0.677--0.817 & 0.624--0.796 & $-0.118$--0.194 & $-0.183$--0.269 \\
\hline
\end{tabular}
\end{table*}

\subsection{Possible Binary Captures after Active Pairs}\label{sec:capture_after_pairs}

A candidate pair is considered a possible binary capture only if one 
member is numerically removed and the catalogue flags the surviving 
member as its primary. Because this numerical removal occurs between 
two consecutive outputs, both SMBHs are present in the preceding 
output, whereas only the designated primary remains in the subsequent 
one. Conversely, if a member is removed but algorithmically assigned to 
a different primary, the pair is classified as a non-event. For pairs 
where both SMBHs survive until the final simulation output, the available 
tracking period simply concludes without any recorded binary capture.

To illustrate these three-dimensional orbital histories, we examine a 
specific capture event as an example. At $z=1.499$, SMBH 33570 stands 
as the most massive member of the dual-AGN sample, boasting a mass of 
$M_{\rm BH}=4.81\times10^{8}\,M_\odot$. Its active companion, SMBH 161359, 
has a mass of $M_{\rm BH}=2.85\times10^{7}\,M_\odot$ and resides at a 
separation of 3.22 pkpc. Between outputs 117 and 118, SMBH 161359 is 
numerically removed, and the catalogue designates SMBH 33570 as its 
primary. Notably, the recorded history of SMBH 33570 reveals that 16 
other removed SMBHs were also directly flagged as being swallowed by 
this same primary.

\begin{figure*}
\centering
\includegraphics[width=\textwidth]{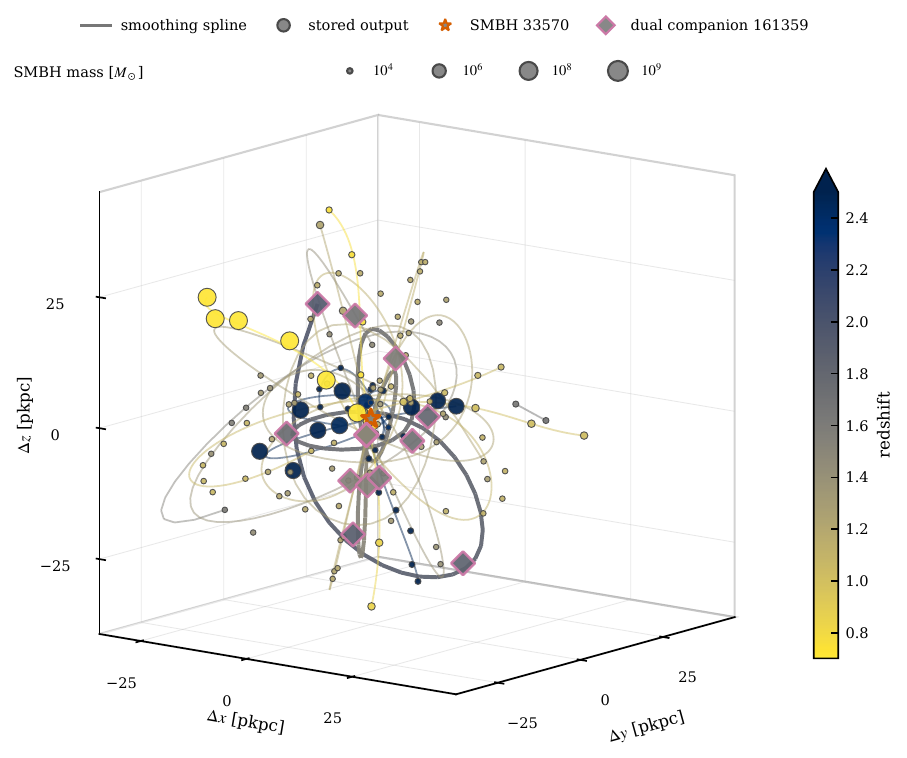}
\caption{Three-dimensional trajectories associated with SMBH 33570, the most
massive member of the dual AGN sample at $z=1.499$. Coordinates give physical
positions relative to SMBH 33570. We fit the three coordinates against cosmic
time with smoothing splines formed from polynomials of degree no greater than
three. The target residual combined over the three coordinates is 3 pkpc.
The fits remain within the sampled intervals and match the end points. Symbols
mark the positions saved in HR5. Symbol area gives SMBH mass while the color
of each symbol and curve gives redshift. The color scale covers
$0.70\leq z\leq2.5$, which holds 83 percent of the saved positions, and the
earlier positions take the color of $z=2.5$. An orange outline marks SMBH 33570 at
selection and a magenta outline marks the active companion, SMBH 161359. The
thick curve is the trajectory of SMBH 161359 and all other curves share one
thinner width.
SMBHs with only one saved position appear without a fitted curve. The fitted
curves guide visual interpretation and do not establish bound orbital motion
or physical coalescence.}
\label{fig:massive_dual_trajectory}
\end{figure*}

Figure~\ref{fig:massive_dual_trajectory} visualizes the trajectories of 
SMBH 33570, its companion SMBH 161359, and the other removed SMBHs, 
plotted in physical coordinates centered on SMBH 33570 at each output. 
Each trajectory traces the final continuous segment within a 50~pkpc 
radius over the preceding $1\,\mathrm{Gyr}$, terminating at the last 
output where the secondary SMBH remains resolved. 

Because the discrete 
simulation outputs leave some trajectories sparsely sampled, we 
interpolate each coordinate as a function of cosmic time using a 
smoothing spline. This spline employs piecewise polynomials up to the 
third degree, constraining the combined three-dimensional residual to 
approximately 3 pkpc. The order of the fit depends on the available data: 
four or more saved positions enable a cubic spline, three positions 
allow a quadratic fit, and two positions dictate a linear interpolation. 
Naturally, an SMBH recorded at only a single output is represented as an 
isolated point. For the companion SMBH 161359, whose trajectory is drawn as 
the thick curve, the 12 saved positions lie between 2.4 and 4.4 pkpc from
the fitted curve, apart from the two end points that the fit matches by
construction. Their root-mean-square offset is 3.0 pkpc, consistent with the
approximately 3 pkpc constraint on the combined three-dimensional residual.
Individual positions can therefore lie farther than 3 pkpc from the curve.
The offsets of the magenta symbols reflect the adopted smoothing.

By construction, every fitting curve is strictly confined to the sampled 
time interval and exactly anchors to both end points. In the figure, 
symbols denote the actual positions saved in the HR5 simulation, with 
the symbol area scaling by the recorded SMBH mass and the color 
encoding the redshift. While these fitted curves effectively bridge the 
visual gaps between discrete outputs, they do not introduce any new 
phase-space information. Furthermore, the dual-AGN classification 
applies strictly to output 117, as luminosities were not computed for 
most intermediate outputs. Ultimately, neither the spline-fitted 
curves nor the raw saved positions can definitively establish whether 
the SMBHs are on true bound orbits, nor do they physically verify the 
algorithmic capture assignments.

The dual-AGN candidates and single-AGN pairs intrinsically differ in 
their mass ratios, spatial separations, and relative speeds. Consequently, 
a direct comparison of their respective capture fractions would inevitably 
confound the effects of simultaneous AGN activity with underlying differences 
in orbital kinematics. To disentangle these effects, we restrict our 
analysis to systems containing exactly two SMBHs with 
$M_{\rm BH}\geq10^{6}\,M_\odot$, characterizing each pair by the following 
four-dimensional feature vector:
\begin{equation}
\begin{aligned}
\boldsymbol{x}=(&\log_{10}M_1,\ \log_{10}q,\ \log_{10}r_{\rm 3D},\\
&\log_{10}[v_{\rm rel}+10\,\mathrm{km\,s^{-1}}]).
\end{aligned}
\label{eq:matching_properties}
\end{equation}

Prior to matching, we normalize each quantity by its pooled standard 
deviation. A nearest-neighbor matching algorithm is then employed without 
replacement to assign one single-AGN pair to each dual-AGN candidate. 
At $z=2.848$, this procedure successfully pairs all 258 dual-AGN candidates 
with 258 out of the 369 available single-AGN pairs. Similarly, at $z=1.499$, 
all 186 dual-AGN candidates are matched against a pool of 828 single-AGN 
pairs. Demonstrating the efficacy of this matching, the maximum absolute 
standardized mean difference across covariates drops significantly from 
0.368 to 0.114 at $z=2.848$, and from 0.452 to 0.048 at $z=1.499$.

\begin{figure*}
\centering
\includegraphics[width=\textwidth]{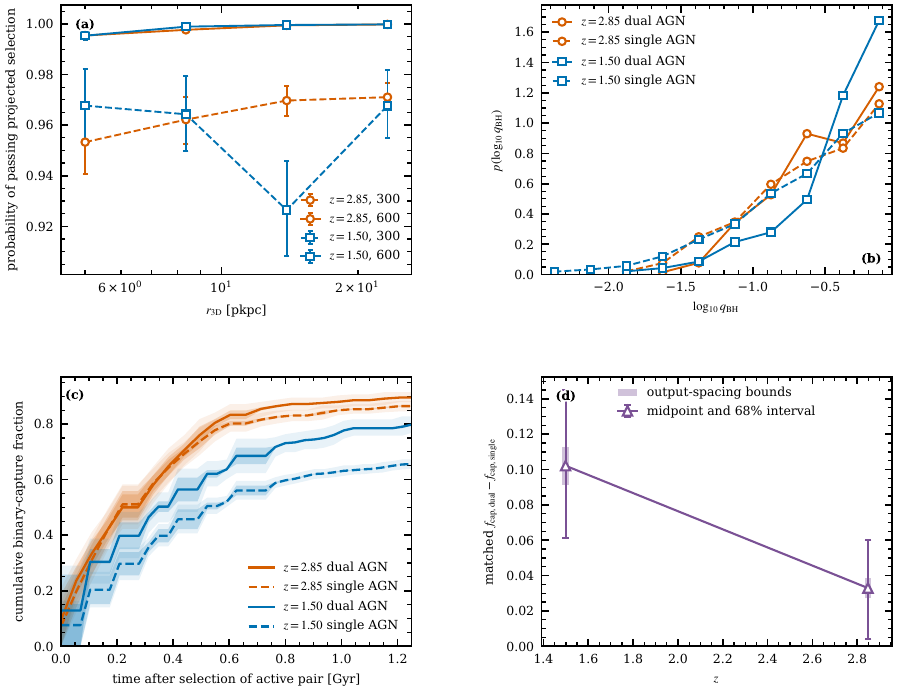}
\caption{Observational selection and later possible binary captures of the
active SMBH pairs in HR5. Panel (a) gives the probability that a dual AGN
candidate selected in three dimensions satisfies the limit on projected
separation and the indicated line-of-sight velocity limit over 128 viewing
directions. Panel (b) compares the distributions of SMBH mass ratios for the
dual AGN and single-AGN samples for systems that contain exactly two SMBHs.
Panel (c) shows the cumulative fraction followed by a possible binary capture.
Dark bands show the lower and upper cumulative fractions allowed by the
interval between outputs of each numerical removal. Light bands enclose
the central 68 percent range from 500 resamplings of the systems. Panel (d)
shows the excess for the matched dual AGN candidates at $1\,\mathrm{Gyr}$.
Thick vertical intervals give the bounds set by the spacing between outputs. Thin vertical intervals enclose the central 68 percent range of the
excess calculated from interval midpoints in the bootstrap resampling.}
\label{fig:dual_precursors}
\end{figure*}

Because the exact time of numerical removal is strictly bracketed by 
two consecutive simulation outputs, Figure~\ref{fig:dual_precursors}(c)
shows the cumulative fractions of pairs followed by a possible binary capture,
and Table~\ref{tab:matched_capture}
reports the derived lower and upper bounds of the capture fractions 
evaluated at a 1~Gyr baseline.
The fractional excess exhibited by the 
dual-AGN candidates ranges from 0.027 to 0.039 at $z=2.848$, and from 
0.091 to 0.113 at $z=1.499$. It is crucial to note that each range 
represents the deterministic limits imposed by the discrete output spacing 
rather than a statistical confidence interval. Evaluating the midpoints 
of these intervals yields an estimated excess of $0.033^{+0.027}_{-0.029}$ 
and $0.102^{+0.043}_{-0.041}$, where the quoted uncertainties enclose 
the central 68 percent range derived from 500 bootstrap resamplings 
of the matched systems (Figure~\ref{fig:dual_precursors}(d)).

Even after explicitly controlling for the four kinematic and mass 
properties of each pair, the two populations maintain a positive 
association between simultaneous AGN activity and a subsequent possible 
binary capture. However, we strongly caution that this measurement 
proves neither an accelerated orbital decay nor a genuine physical 
coalescence, primarily because the surviving primary in each event 
is algorithmically assigned rather than directly identified through 
resolved physical interactions.

Furthermore, this observed positive association stands in stark contrast 
to the host-galaxy evolution results presented in 
Section~\ref{sec:host_evolution}. The host-galaxy analysis relies on 
directly identified PSB galaxies rather than assigned primaries, and 
it finds no measurable difference in merger rates once both SMBH and 
host properties are fully matched. Therefore, these two tests probe 
fundamentally different evolutionary stages and should not be trivially 
synthesized into a single delay measurement.

This discrepancy can be further understood by examining the differing 
covariates controlled in each test. While the host-galaxy test matches 
eight properties including the stellar masses and gas-to-stellar mass 
ratios of both hosts, the capture test controls solely the four SMBH 
properties formulated in Equation~\ref{eq:matching_properties}. 
Consequently, the host mass and gas content remain unconstrained in 
the capture analysis. Because dual-AGN candidates systematically inhabit 
more massive and gas-rich environments than single-AGN pairs with 
identical SMBH properties, a significant portion of the measured capture 
excess may stem from these residual environmental disparities rather than 
from the simultaneous AGN activity itself. We test this with three further
controls, summarized in Table~\ref{tab:matched_capture}. The first keeps the
four SMBH properties but restricts both samples to pairs in two distinct PSB
galaxies that pass the FABLE mass analogue. The second adds the stellar masses
and gas-to-stellar mass ratios of both hosts in the propensity-score matching
of Section~\ref{sec:host_evolution}, without the FABLE mass analogue. The third
combines these controls and uses the matched sample of
Section~\ref{sec:host_evolution}.

At $z=1.499$ the excess survives either control alone. It is
$0.093^{+0.062}_{-0.057}$ with the FABLE mass analogue and
$0.099^{+0.050}_{-0.056}$ with the host properties, close to the value of
0.102 found with the SMBH properties alone. Only the combination removes it:
the 93 dual AGN candidates of the matched sample of
Section~\ref{sec:host_evolution} have a subsequent possible binary capture
fraction of 0.731--0.742, compared with 0.731 for the single-AGN pairs, and
the excess becomes $0.005^{+0.065}_{-0.064}$. At $z\simeq2.85$, where the
excess with the SMBH properties alone is only 0.03 to 0.05, either control
brings it close to zero, and at $z=3.394$ the matched sample of
Section~\ref{sec:host_evolution} shows a deficit of
$-0.060^{+0.048}_{-0.047}$.

The propensity matching admits many nearly equivalent solutions, so we repeated
it 100 times after perturbing the host masses by one part in $10^{12}$. Without
the FABLE mass analogue, the excess at $z=1.499$ has a median of 0.106 and stays
between 0.099 and 0.115 in all 100 repetitions. With it, the matching passes the
balance criterion 99 times, with a median excess of 0.016 and a range from
$-0.016$ to 0.037. At $z\simeq2.85$ the medians without the FABLE mass analogue
are $-0.005$ and $-0.043$. The excess at fixed SMBH properties is therefore not
robust. It vanishes at $z=1.499$ only when the host properties are matched
among hosts above the FABLE mass analogue, that is, among hosts resolved by at
least about 100 stellar particles, for which the stellar masses and gas
fractions are best measured. The combined-control excess is lower than the
excesses from the FABLE-only and host-property-only controls by 0.088 and
0.094, respectively. These differences are about 1.4 and 1.5 times the
combined sample's positive bootstrap uncertainty of 0.065. The combined
sample's 68 percent bootstrap interval includes zero, and this comparison does
not establish a significant difference between the matching schemes. We
therefore
do not attribute the excess to simultaneous activity, but the present samples
cannot assign it to a single property of the host galaxies.

\begin{table*}
\centering
\caption{Fractions of the matched dual AGN candidates and the matched
single-AGN pairs followed by a possible binary capture within
$1\,\mathrm{Gyr}$, for four sets of controls. Ranges in $f_{\rm dual}$ and
$f_{\rm single}$ give the bounds set by the spacing between outputs. The excess
is the mean of the interval midpoints of $f_{\rm dual}-f_{\rm single}$, with
the central 68 percent range of bootstrap resamplings of the matched systems.
``SMBH'' matches the four properties of Equation~\ref{eq:matching_properties}
by nearest neighbour. ``FABLE'' restricts both samples to pairs in two distinct
PSB galaxies that pass the FABLE mass analogue. ``Host'' adds the stellar masses
and gas-to-stellar mass ratios of both hosts in the propensity-score matching
of Section~\ref{sec:host_evolution}. The last two rows are the matched sample of
Section~\ref{sec:host_evolution}. The propensity matchings are listed at the
outputs where they satisfy the balance criterion. The nearest-neighbour
matching with the FABLE mass analogue leaves a maximum absolute standardized
mean difference of 0.26 at $z=2.848$ and 0.07 at $z=1.499$.}
\label{tab:matched_capture}
\begin{tabular}{lrrrrr}
\hline
Controls & $z$ & $N_{\rm match}$ & $f_{\rm dual}$ & $f_{\rm single}$ & Excess \\
\hline
SMBH & 2.848 & 258 & 0.876--0.884 & 0.845--0.849 & $0.033^{+0.027}_{-0.029}$ \\
SMBH & 1.499 & 186 & 0.774--0.780 & 0.667--0.683 & $0.102^{+0.043}_{-0.041}$ \\
SMBH + FABLE & 2.848 & 206 & 0.854--0.864 & 0.864--0.869 & $-0.007^{+0.034}_{-0.034}$ \\
SMBH + FABLE & 1.499 & 97 & 0.732--0.742 & 0.639--0.649 & $0.093^{+0.062}_{-0.057}$ \\
SMBH + host & 2.859 & 106 & 0.858 & 0.877 & $-0.019^{+0.047}_{-0.047}$ \\
SMBH + host & 1.499 & 141 & 0.738--0.745 & 0.638--0.645 & $0.099^{+0.050}_{-0.056}$ \\
SMBH + host + FABLE & 3.394 & 42 & 0.905 & 0.952--0.976 & $-0.060^{+0.048}_{-0.047}$ \\
SMBH + host + FABLE & 1.499 & 93 & 0.731--0.742 & 0.731 & $0.005^{+0.065}_{-0.064}$ \\
\hline
\end{tabular}
\end{table*}

\subsection{Outcomes of the Active Pairs}\label{sec:outcome_ledger}

The matched comparison above asks whether simultaneous activity raises the
rate of possible binary captures. A separate question is what becomes of the
active pairs themselves, and it can be answered without any matching. We
therefore follow every dual-AGN candidate to the final output and record which
of four mutually exclusive outcomes it reaches. We use the pairs in which both
members satisfy $M_{\rm BH}\geq10^{6}\,M_\odot$ and lie inside the mask, and we
count each pair once, at its first appearance. This yields 1,101 pairs
distributed over $z=4.074$, 3.394, 2.848 and 1.499. The 21 pairs that appear
only at $z=0.625$ are set aside, because the run holds no later output in which
to follow them.

The first outcome is a possible binary capture of the two members with each
other: one member is numerically removed and the catalogue assigns the other
as its primary. The second is intervention by a third SMBH, which removes one
member before the two meet. The third and fourth split the second according to
whether the two members nevertheless end up inside the same surviving SMBH once
the chain of assigned primaries is followed to the final output. We apply the
capture test in both directions, because either member may be the one removed.
This choice is not cosmetic. Requiring specifically that the less massive member
be the one removed lowers the fraction from 0.891 to 0.804, since in 96 of the
981 events it is the member that was more massive at the observed epoch which is
later removed, the other having grown past it in the interim. The median mass
ratio of those 96 pairs at the observed epoch is only 1.45, so the reversal
asks little of the intervening growth.

Table~\ref{tab:outcome_ledger} gives the ledger. Of the 1,101 pairs,
$981$ ($0.8910\pm0.0094$) are followed by a possible binary capture of the two
members with each other, $99$ ($0.0899\pm0.0086$) have a third SMBH remove one
member first, and $21$ ($0.0191\pm0.0041$) still hold two resolved SMBHs at
$z=0.625$. The last group is small and genuine: every one of their 42 member
SMBHs carries a null merger identifier and remains present at the final tree
step, and their median separation at selection is $25.4\,\mathrm{pkpc}$. The
direct fraction declines from $0.921$ at $z=4.074$ to $0.825$ at $z=1.499$
while the still-separate fraction rises from $0$ to $0.069$, which is what the
shrinking amount of remaining cosmic time requires and not a change in the
pairs. For the events that do occur, the interval between the observed epoch
and the numerical removal has a median of $0.197\,\mathrm{Gyr}$ and a central
68 percent range of $0.033$ to $0.510\,\mathrm{Gyr}$.

Following the assigned primaries onward changes the reading of the third-body
class. Of its 99 pairs, 74 still end inside a single surviving SMBH, after a
median further $0.54\,\mathrm{Gyr}$, so only $25$ pairs ($0.0227\pm0.0045$) end
the run inside genuinely distinct SMBHs and $1,055$ of the $1,101$
($0.9582\pm0.0060$) share a terminal survivor. That last number must be read
against a control, and the appropriate one is not a random pair of SMBHs drawn
from the box. Random pairs drawn from the same FoF halo at the same epoch share
a terminal survivor $0.858$ of the time (4,393 of 5,120 draws over 256 halos),
and the offset pairs, which pass the same separation and mass cuts with only one
active member, reach $0.865$ (1,527 of 1,765). The dual-AGN candidates therefore
exceed a same-halo baseline by roughly ten points rather than by the whole of
$0.958$, and the third-body class, at $74/99=0.747$, sits below that baseline.
At fixed separation the dual excess over the offset pairs is nonetheless
consistent and in the same direction as the result of
Section~\ref{sec:capture_after_pairs} at fixed SMBH properties. In each of five separation bins between
0 and $30\,\mathrm{pkpc}$, the direct fraction of the dual candidates exceeds
that of the offset pairs, by 0.03 in the closest bin and by 0.13 in the widest,
and both fractions decline almost monotonically with separation.

The entire ledger rests on the assigned primaries, so we subject them to a test
that the assignment heuristic of Section~\ref{sec:receiver_association} never
applies to itself, namely mass conservation. For the 981 direct captures, the
mass gained by the assigned primary across the capture interval is at least
$0.9$ times the mass of the removed SMBH in 99.5 percent of cases, with a median
ratio of $1.81$; only four primaries gain less than half, and none loses mass.
The test is necessary rather than sufficient, since a primary that removes
several SMBHs in one interval or accretes rapidly passes it trivially, but it is
the first quantitative evidence that the assignment is not arbitrary for this
sample, and it bounds a caveat that Section~\ref{sec:receiver_validation} can
otherwise only state in full generality. We emphasise that none of this
establishes physical coalescence. The ledger records where the simulation's own
bookkeeping places each SMBH, and the numerical removal remains a resolution
effect rather than a resolved dynamical event.

\begin{table*}
\centering
\caption{Outcomes of the 1,101 dual-AGN candidates with both members above
$10^{6}\,M_\odot$ inside the mask, counted once per pair at first appearance and
followed to the final output. ``Direct'' denotes a possible binary capture of
the two members with each other, in either direction. ``Third body'' denotes
removal of one member by a third SMBH first, and is split according to whether
the two members nevertheless end inside a common surviving SMBH once the chain
of assigned primaries is followed. ``Separate'' denotes two resolved SMBHs still
present at $z=0.625$. Uncertainties on the totals are binomial.}
\label{tab:outcome_ledger}
\begin{tabular}{rrrrrrr}
\hline
& & & \multicolumn{3}{c}{Third body} & \\
\cline{4-6}
$z$ & $N_{\rm pair}$ & Direct & Total & Common survivor & Distinct & Separate \\
\hline
4.074 & 178 & 164 & 14 & 11 & 3 & 0 \\
3.394 & 328 & 302 & 22 & 20 & 2 & 4 \\
2.848 & 378 & 336 & 40 & 31 & 9 & 2 \\
1.499 & 217 & 179 & 23 & 12 & 11 & 15 \\
\hline
All & 1,101 & 981 & 99 & 74 & 25 & 21 \\
Fraction & & $0.8910$ & $0.0899$ & $0.0672$ & $0.0227$ & $0.0191$ \\
& & $\pm0.0094$ & $\pm0.0086$ & $\pm0.0075$ & $\pm0.0045$ & $\pm0.0041$ \\
\hline
\end{tabular}
\end{table*}

\section{Discussion}\label{sec:discussion}

\subsection{Binary Capture and Physical Coalescence}

In the HR5 simulation, two sink particles are numerically merged when 
their spatial separation falls below four times the minimum grid 
resolution ($\sim 4\,\mathrm{pkpc}$) and their relative speed drops 
below the two-body escape velocity \citep{Lee2021}. We designate this 
algorithmic event as a ``binary capture.'' However, this numerical 
capture radius is several orders of magnitude larger than the sub-parsec 
scales where gravitational wave emission rapidly drives an SMBH binary 
toward a genuine physical coalescence. In reality, the intermediate 
orbital evolution bridging these two scales is governed by complex 
processes, including stellar scattering, gas dynamics, and the dynamical 
response of dark matter. Consequently, even a direct identification of 
the true partner in each numerical capture would merely define a 
population of \textit{candidate} binaries, rather than confirming a 
population of physical coalescences.

The phase-space test of Section~\ref{sec:receiver_validation} imposes a further
limitation. The escape speeds of the candidate pairs have a median of only
$0.78\,\mathrm{km\,s^{-1}}$ and remain below $10\,\mathrm{km\,s^{-1}}$ for 94.6
percent of the candidate pairs, because most removed SMBHs remain near the
seed mass. The 26 pairs that pass are massive and close, with a median total
mass of $5.2\times10^{8}\,M_\odot$ against $4.0\times10^{5}\,M_\odot$ for the
full sample and a median separation of $2.5\,\mathrm{pkpc}$ against
$4.6\,\mathrm{pkpc}$. The test therefore asks whether two isolated point
masses are mutually bound, not whether the pair shares a galactic nucleus.

\begin{figure}
\centering
\includegraphics[width=\columnwidth]{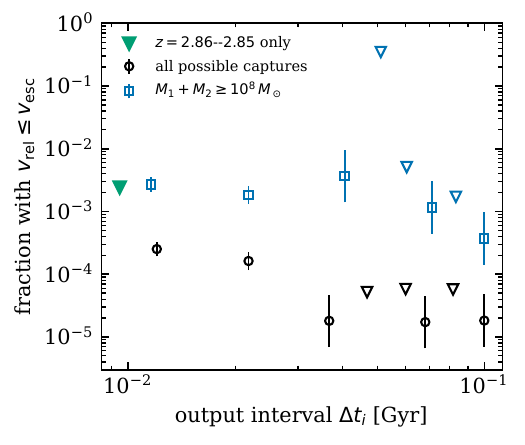}
\caption{Fraction of possible binary captures outside the zoom-boundary mask with
$v_{\rm rel}\leq v_{\rm esc}$ at the last common output as a function of the
output interval $\Delta t_i$, for all events and for pairs with a total mass
of at least $10^{8}\,M_\odot$. Bins contain equal numbers of events. Error bars
are 68 percent Wilson intervals and open triangles give 95 percent upper
limits for bins without a bound pair. The filled triangle gives the upper
limit for the interval from $z=2.86$ to 2.85 alone.}
\label{fig:bound_spacing}
\end{figure}

The outcome of the test also depends on the spacing of the outputs, because widely
spaced outputs can miss the final orbital decay before a removal.
Figure~\ref{fig:bound_spacing} shows the bound fraction as a function of the
output interval. The quartile with the narrowest intervals,
$\Delta t_i\leq0.026\,\mathrm{Gyr}$, contains 23 of the 26 bound pairs and has a
bound fraction of $2.1\times10^{-4}$, against $9.1\times10^{-6}$ in the other
three quartiles. The narrow intervals, however, lie mostly at $z<1.5$, where
massive SMBHs exist. Pairs with a total mass of at least
$10^{8}\,M_\odot$ make up 8.8 percent of the narrowest quartile but only 1.9
percent of the rest. This massive subset includes 25 of the 26 bound pairs. Within this
massive subset the bound fraction is $2.8\times10^{-3}$ below the median
interval of $0.022\,\mathrm{Gyr}$ and $3.8\times10^{-4}$ above it. Both the
mass of the pair and the output spacing therefore affect the outcome.

The finely sampled interval from $z=2.86$ to 2.85, with
$\Delta t_i=0.0095\,\mathrm{Gyr}$, contains 1,251 possible binary
captures outside the zoom-boundary mask, none of which is bound. None of these pairs reaches
$10^{8}\,M_\odot$, and their median escape speed is
$1.0\,\mathrm{km\,s^{-1}}$ against a median relative speed of
$244\,\mathrm{km\,s^{-1}}$. At the bound fraction of the narrowest quartile,
0.26 bound pairs would be expected, so the absence is consistent with
sampling noise. The subsequent removal of the sink particle confirms only that
the HR5 capture criteria were met \textit{between} outputs. The phase-space
test therefore cannot establish the assigned primaries as bound systems, and
whether the two SMBHs occupied a common nucleus at their last common output
remains open until capture partners are logged at runtime.

Nevertheless, the recorded histories of sink particles still dictate the 
total number and redshift distribution of the numerical removals that 
define these possible binary captures. While estimates of the surviving 
SMBH mass, the mass ratio, and the relative orbital parameters inherently 
depend on the choice of the assigned primary, this dependence is less 
precarious than the wide search radius might imply. As demonstrated in 
Section~\ref{sec:receiver_association}, identifying the primary based on 
the closest proximity, the highest mass, or the matching mass increment 
yields identical assignments for over 99 percent of the removals within 
a test interval. The fundamental ambiguity is therefore not which heuristic 
best ranks the candidates, but whether the true physical partner is even 
among them---a definitive answer that only continuous, direct recording of 
capture events can provide. Consequently, these algorithmically assigned 
pairs can serve as robust initial conditions for subsequent sub-grid 
integrations of physical orbits only if direct runtime records explicitly 
verify the capture partners. Similar numerical challenges are noted in the 
FABLE simulations, where premature removals and the numerical displacement 
of black hole particles require explicit corrections; mitigating these 
numerical artifacts significantly suppresses the population of high-mass 
merger events \citep{Buttigieg2025}.

Finally, analytic orbital decay timescales derived for halos or entire 
galaxies must not be applied indiscriminately following a numerical 
encounter. Because these analytic formulations typically describe the 
protracted evolution from the virial radius down to the galactic center, 
imposing such a delay after an encounter has already reached kiloparsec 
scales would result in double-counting a significant portion of the 
orbital decay. To accurately trace the sub-grid evolution, a physical 
delay model must strictly initialize at the exact spatial scale of the 
numerical encounter, meticulously preserving the specific mass, redshift, 
and local environmental properties of each individual event.
\subsection{Active SMBH Pairs as Precursors}

A closely separated pair of luminous SMBHs ($< 30\,\mathrm{pkpc}$) 
constitutes a fundamentally distinct population from a system hosting 
only a single active SMBH. Prior to matching, the dual-AGN candidates 
systematically exhibit higher SMBH mass ratios. Our rigorous one-to-one 
matching procedure effectively mitigates these measurable baseline 
disparities in primary mass, mass ratio, spatial separation, and relative 
speed. Even after this control, at both redshifts evaluated, a significantly 
larger fraction of dual-AGN candidates evolves into a possible binary 
capture. The matched samples therefore retain an association between
simultaneous SMBH activity and a subsequent binary capture at fixed SMBH
properties. The association disappears when the host stellar masses and gas
fractions are matched among hosts above the FABLE mass analogue, although it
survives either of these two controls applied alone.

However, this statistical association alone does not isolate the 
underlying physical mechanism. A myriad of confounding factors such as 
local gas richness, host-galaxy mass ratios, orbital geometries, and 
nuclear structural properties, can simultaneously drive both elevated 
SMBH luminosities and accelerated orbital evolution \citep{Capelo2017, 
Chen2023, Saeedzadeh2024}. Recall that the host-galaxy analysis (which 
robustly matches eight comprehensive properties and tracks directly 
identified PSB galaxies) finds no measurable disparity between the matched 
samples in the fraction of galaxy pairs merging within $0.5\,\mathrm{Gyr}$.
The same matched sample also shows no excess of later possible binary
captures (Section~\ref{sec:capture_after_pairs}). A positive correlation
with possible binary capture therefore depends on which host galaxies enter
the comparison and which of their properties are controlled. The present
samples cannot assign it to a single host property, but its sensitivity to
these controls shows that it is no evidence that dual-AGN activity physically
accelerates orbital decay.

\subsection{Comparison with FABLE}

Unlike HR5, the FABLE simulation runs completely down to $z=0$ and 
directly records both black hole particles involved in any event it 
classifies as a numerical merger. Applying comparable mass thresholds 
for both SMBHs and their hosts, FABLE reports that 513 out of 10,716 
numerical mergers require no additional delay time prior to host-galaxy 
coalescence, yielding a baseline fraction of 0.0479 \citep{Buttigieg2025}. 
Because HR5 terminates at $z=0.625$ and lacks a direct runtime log of 
capture partners, a strict numerical comparison between the two 
simulation catalogues is fundamentally unfeasible.

Instead, we evaluate how the HR5 results respond as the heuristic criteria 
for assigning the primary become progressively more restrictive. Our 
baseline FABLE-mass analogue sample contains 18,851 possible binary 
captures. Enforcing a rule that restricts each surviving SMBH to absorbing 
only a single removed SMBH per output reduces this tally to 16,625 
events. Imposing the further kinematic requirement that the two SMBHs 
(treated strictly as isolated point masses) satisfy $v_{\rm rel}\leq v_{\rm esc}$ 
at their last common output drastically decimates the sample to a mere 
20 events, too few for a meaningful fraction. Of these 20 events, 16 have a 
certain outcome, which corresponds to a 95 percent Wilson interval of 0.58 
to 0.92 for the fraction that requires no added host delay. This interval
overlaps those of the two larger samples. Table~\ref{tab:fable_sensitivity} gives the timing bounds 
for the two larger samples. This severe reduction implies that the phase-space test fundamentally 
isolates a different physical sub-population, rather than simply refining 
the statistical precision of the original full sample.

Ultimately, the capture fractions derived from HR5 do not present 
compelling evidence for a genuine physical discrepancy with FABLE. Several 
methodological differences naturally account for the apparent contrasts: 
HR5 equates the total mass of a PSB galaxy with the host mass, whereas 
FABLE measures the host mass explicitly within twice the stellar half-mass 
radius. Furthermore, the stringent phase-space test applied in HR5 
deliberately omits the gravitational contributions of the host potential 
and unresolved background matter when computing $v_{\rm esc}$. Most 
importantly, the identity of the HR5 primary remains a post-processing 
assignment based purely on proximity and mass heuristics. Consequently, 
this comparative exercise primarily gauges the sensitivity of our derived 
fractions to these algorithmic assignments; it does not measure a genuine 
physical divergence in orbital decay timescales between the two simulations.

\begin{table*}
\centering
\caption{Sensitivity of the timing of host evolution in HR5 to the assigned primary under the FABLE mass analogue. Fractions give the lower and upper
limits on systems that require no additional time for the two host galaxies to merge.
The last row quotes the published FABLE fraction for reference only. FABLE
records its merger partners directly, ends at $z=0$, and measures host mass in a
different aperture. The FABLE fraction is therefore not commensurable with the
HR5 rows above it.
The HR5 rows show how the same HR5 measurement moves as the tests of the
assigned primary tighten.}
\label{tab:fable_sensitivity}
\begin{tabular}{lrr}
\hline
Selection & Number of events & Fraction requiring no added host delay \\
\hline
All HR5 assignments & 18,851 & 0.635--0.885 \\
One assignment per survivor and output & 16,625 & 0.644--0.887 \\
\hline
FABLE numerical partners (not commensurable) & 10,716 & 0.0479 \\
\hline
\end{tabular}
\end{table*}

\subsection{Massive SMBHs and Their Host Galaxies}

Relative to the observed local relation between SMBH mass and host galaxy
mass, HR5 underestimates the SMBH masses in intermediate- and high-mass
galaxies at $z=0.625$. Its relation is shallower than the observed one, and
at fixed galaxy mass its SMBHs are about 0.5 dex less massive than those of
Horizon-AGN \citep{Lee2021}. Galaxies with stellar masses of $10^{10}$ to
$10^{11}\,M_\odot$ also grow more slowly in HR5 than in Horizon-AGN below
$z=3$ \citep{Lee2021}. This apparent shortage of massive SMBHs cannot be
assigned to black-hole accretion alone. The massive end of a dual-AGN or binary-capture population
also requires sufficiently massive host galaxies, while the galaxy-merger rate
sets how often those hosts supply close SMBH pairs. The present analysis
measures neither a host-galaxy mass function selected to match the SMBH sample
nor a merger rate that can separate these contributions. It therefore cannot
identify which of black-hole growth, the abundance of massive hosts, or the
supply of galaxy mergers limits the massive end of the HR5 population.

The same distinction limits comparisons with a simulation such as
IllustrisTNG, which adopts a different galaxy-formation calibration
\citep{Pillepich2018}. A difference in the normalization of the
$M_{\rm BH}$--host relation alone does not determine the corresponding change
in a dual-AGN census or a gravitational-wave prediction. A controlled
comparison must apply a common SMBH and host selection, measure the massive
host abundance and merger supply, and then propagate the directly identified
binary population through the same coalescence model.

\subsection{Limits of the Present Population}

Because the HR5 simulation terminates at $z=0.625$, the observed decline 
in the abundance of dual-AGN candidates cannot definitively constrain the 
present-day population without invoking explicit extrapolation models. 
Furthermore, the discrete temporal intervals between simulation outputs 
inherently degrade the resolution of the inferred capture rates, as our 
analysis frequently forces multiple potential binary captures into a single 
time bin. While our effective analysis volume systematically excludes regions 
near the computational boundary, residual spatial variations in adaptive 
mesh refinement and sink particle sampling may still persist.

Currently, we designate a surviving primary SMBH merely by cross-referencing 
the numerical histories of removed and surviving sink particles. In dense 
galactic environments harboring multiple potential companions, this heuristic 
becomes particularly entangled: for 6.54 percent of the possible binary 
captures, our algorithm assigns multiple removed SMBHs to a single surviving 
primary within the exact same output. Although the phase-space test 
effectively exposes this algorithmic ambiguity, it fundamentally cannot 
unearth the true physical partner. Only implementing a continuous, direct 
runtime log of binary captures can definitively resolve these pairings.

Our comparative analyses of mass-limited active pairs rely on sparse 
outputs at $z=2.848$, $z=1.499$, and $z=0.625$. Unfortunately, this 
coarse temporal sampling restricts our ability to measure either the 
continuous duration of simultaneous AGN activity or the ratio of active 
duty cycles to the total residence time at separations below $30\,\mathrm{pkpc}$. 
Additionally, estimating the neutral hydrogen column density along the 
six available coordinate axes is an imperfect substitute for a rigorous 
radiative transfer calculation of spectral attenuation. While direct PSB 
assignments successfully identify both host galaxies for 12,614 out of 
12,620 spatially selected active pairs, the merger tree only brackets a 
galaxy merger between two discrete outputs rather than pinning it to a 
precise cosmic time. Consequently, the catalogued numerical event does 
not necessarily coincide with the actual physical coalescence of the two 
galaxies. Finally, the discrepant physical apertures employed to calculate 
stellar masses in HR5 and FABLE present an additional hurdle, limiting 
the scope of any strict quantitative comparison between their respective 
host-galaxy populations.

\subsection{Requirements for a Physical Coalescence Calculation}

The dynamical friction acting on an SMBH binary severely diminishes once the 
pair scatters away the intersecting background stars, often causing the 
orbital decay to stall at parsec-scale separations. To accurately estimate the true physical coalescence timescale, one must 
carefully integrate across three successive physical regimes. The first 
regime spans the descent from the macroscopic scale of numerical binary 
capture down to approximately $1\,\mathrm{pc}$. The second phase governs 
the critical intermediate evolution from $1\,\mathrm{pc}$ down to 
$0.01\,\mathrm{pc}$, where three-body scattering off the stellar loss cone 
and torques from any circumbinary gas compete. The final 
regime encompasses the highly compact orbit where gravitational wave 
emission dictates the rapid inspiral. None of the three is resolved here, and 
the first is the one that HR5 constrains least, because the numerical capture 
radius of $4\Delta x$ already exceeds the influence radius of every SMBH in 
the catalogue. Binaries for which the cumulative 
decay time exceeds the available cosmic time must be strictly classified 
as stalled or incomplete, rather than assumed to be physical coalescences.

As demonstrated by our phase-space test, the current HR5 catalogue will 
play a strictly circumscribed role in this subsequent study. Specifically, 
the numerical binary captures will supply a baseline cosmological reference 
rate, while the active SMBH pairs will furnish a matched comparison 
population for studying simultaneous accretion. However, candidate pairs 
established solely via the post-processing association of removed sink 
particles must not be used to seed the initial conditions for physical 
binary integrations. Direct runtime tracking is an absolute prerequisite 
to confirm the capture partners. While the host-galaxy catalogues offer 
valuable environmental context for population-level tests, they cannot 
rectify an intrinsically flawed primary assignment.

Ultimately, generating robust predictions for Pulsar Timing Arrays (PTAs) 
mandates the use of a chirp-mass distribution derived from directly 
identified binaries, mathematically convolved with both the true probability 
of physical coalescence and the frequency-dependent residence time. Applying 
a simplistic fixed time offset or assuming a constant emission duration 
wholly fails to capture the intricate physical quantities required for 
precise PTA source modeling.

\section{Summary}\label{sec:summary}

Over the course of the HR5 simulation, 789,115 sink particles are 
numerically removed. Our saved histories successfully resolve 576,278 
of these removals occurring between consecutive outputs. Consequently, 
the derived volume-averaged rate of possible binary captures represents 
a strict lower limit, inherently constrained by the temporal spacing of 
the outputs. For the $M_{\rm rem}\geq10^{4}\,M_{\odot}$ threshold, this 
rate peaks near $z=3$, an epoch dominated by SMBHs that have not accreted 
significantly beyond their initial seed mass. However, as we impose 
higher thresholds on the directly recorded mass $M_{\rm rem}$, this peak 
systematically shifts toward later cosmic epochs.

While every algorithmically assigned primary satisfies our adopted mass 
and search-distance criteria, a staggering majority fail the phase-space 
test: out of 441,251 pairs with resolved kinematics, a mere 26 satisfy 
the bound condition $v_{\rm rel}\leq v_{\rm esc}$ at their last common 
output. Because the sink particle histories merely log the occurrence 
of a numerical removal without dynamically identifying the actual capture 
partner, the resulting mass ratios and relative orbital parameters 
characterize purely heuristic candidate pairs, rather than physically 
verified coalescing binaries.

Spatially selected active SMBH pairs, defined by a bolometric luminosity 
exceeding $10^{43}\,\mathrm{erg\,s^{-1}}$, first emerge at $z=8.666$. 
Through direct PSB assignments, we successfully identify both host 
galaxies for 12,614 out of the 12,620 active pairs, with the overwhelming 
majority (11,617 pairs) residing in distinct, individual PSB galaxies. 
At $z=2.848$, an output clear of the refinement transitions, spatial
jackknife resampling yields a distinct-host number density of
$(1.45\pm0.12)\times10^{-4}\,\mathrm{cMpc^{-3}}$. The fraction of pairs
hosted by distinct galaxies declines from 0.951 at this output to 0.545 by
$z=0.625$. The evolution of this measured density is well 
characterized by a Madau-Dickinson double power law, peaking at 
$z=2.97^{+0.23}_{-0.88}$.

Focusing on the FABLE-mass analogue, we construct a carefully curated 
sample of 135 matched dual-AGN and single-AGN pairs across two redshifts. 
By meticulously matching both the SMBH and host-galaxy properties prior 
to tracking the PSB galaxies, we find that at both epochs, the bounds on 
the difference in the fraction of hosts merging within $0.5\,\mathrm{Gyr}$ 
robustly encompass zero. Given our sample sizes of 42 and 93 matched 
systems, our statistical power only permits the detection of fractional 
differences exceeding 0.16 and 0.18, respectively. Because the measured 
bounds still accommodate a discrepancy approaching 0.2 at $z=1.499$, this 
comparative analysis places only weak constraints on whether dual-AGN 
activity correlates with host-galaxy mergers. Both applying a tighter 
matching caliper and performing a full bootstrap resampling of the 
matching pipeline corroborate this null conclusion.

In contrast, a secondary comparison that exclusively matches four intrinsic 
SMBH properties---while simultaneously tracking possible binary captures---%
reveals a positive association. Here, the fractional excess for dual-AGN 
systems is bounded between 0.027 and 0.039 at $z=2.848$, and between 0.091 
and 0.113 at $z=1.499$. However, this apparent excess relies on the
heuristic assignment of primaries and on a matching that ignores the host
galaxies. It survives the FABLE mass selection and the matching of host
properties separately, but in the matched sample that applies both it is
$0.005^{+0.065}_{-0.064}$ at $z=1.499$ and $-0.060^{+0.048}_{-0.047}$ at
$z=3.394$. The fragility of these assignments is 
starkly evident in the FABLE-mass analogue: out of 18,851 initial 
assignments, restricting each survivor to a single capture reduces the 
sample to 16,625 events, and imposing the point-mass phase-space test 
decimates it to a mere 20. Consequently, these algorithmically derived 
excesses cannot determine the true probability of physical coalescence.

Ultimately, dynamically recording direct capture partners at runtime 
remains an absolute prerequisite for any genuine physical interpretation 
of sub-grid binaries. While the rate of numerical removals, the 
host-confirmed dual-AGN abundance, and the ensuing host-galaxy evolution 
serve as robust and reproducible macroscopic references from the HR5 
simulation, none of these catalogue-level metrics can substitute for a 
rigorous, environment-dependent calculation of the physical inspiral.
\section*{Data Availability}

The histories of sink particles in Horizon Run 5 belong to the collaboration
and are not distributed with the article. The scripts used for analysis and
figure generation are available at
\href{https://github.com/kjhan0606/fdm_sink_merge}{github.com/kjhan0606/fdm\_sink\_merge}.
The same repository holds the per-output tables which underlie
Tables~\ref{tab:receiver_validation} to \ref{tab:matched_capture} and the
figures, including the effective volume of the zoom-boundary mask at every output.
The catalogue of possible binary captures, which lists every removed SMBH with
its assigned primary and its mask flag, will be shared upon reasonable request
to the corresponding author.

\acknowledgments
We thank the anonymous referee for a careful reading and constructive comments.
The authors thank the Horizon Run 5 collaboration for the simulation and the SMBH histories used in this study. Computational resources were provided by the KIAS Center for Advanced Computation. JK is supported by KIAS Individual Grants (KG039603) at the Korea Institute for Advanced Study. 
YK is supported by Korea Institute of Science and Technology Information (KISTI) under the institutional R\&D project (K26L1M2C3). 
J.H.S. acknowledges support from the National Research Foundation of Korea grant (No. RS2025-00516904) funded by the Ministry of Science, ICT \& Future Planning.
JS and JL are supported by the Korea Astronomy and Space Science Institute under the R\&D program (Project No.2026-1-831-01) supervised by the Korea AeroSpace Administration. This work was also supported by the National Research Foundation (NRF) of Korea grant funded by the Korea government (MSIT, RS2022-NR068800). 
This work benefited from the outstanding support provided by the KISTI National Supercomputing Center and its Nurion Supercomputer through the Grand Challenge Program (KSC-2018-CHA-0003, KSC-2019-CHA-0002). Large data transfer was supported by the Korea Research Environment Open NETwork (KREONET). The authors declare no conflict of interest relevant to the work presented here. The analysis used the Claude and Codex coding assistants to write and to verify
the calculations. The authors designed the analysis, inspected every result, and
take full responsibility for the content of this paper.

\bibliography{references}

\end{document}